\documentclass[sigconf,nonacm]{acmart}
\AtBeginDocument{%
  }

\setcopyright{none}
\usepackage{array,tabularx}
\input{algorithms/preamble}

\graphicspath{{figures/}}
\allowdisplaybreaks
\input{manuscript_commands}

\begin{document}

\title{A GPU Sparse LU Solver for Small Sparse Matrices}

\author{Seungwoo Lee}
\affiliation{%
  \institution{Sogang University}
  \city{Seoul}
  \country{Republic of Korea}}
\email{robert0326@sogang.ac.kr}

\author{Jeeheok Bang}
\affiliation{%
  \institution{Sogang University}
  \city{Seoul}
  \country{Republic of Korea}}
\email{bbangjee@sogang.ac.kr}

\author{Youngmin Yi}
\affiliation{%
  \institution{Sogang University}
  \city{Seoul}
  \country{Republic of Korea}}
\email{ymyi@sogang.ac.kr}

\begin{abstract}
Solving sparse linear systems is often the runtime bottleneck of scientific and engineering applications.
Many applications repeatedly solve linear systems whose values change but whose sparsity pattern stays the same.
For such systems, the analysis can be performed once and reused, and independent systems can be solved together as a batch on the GPU.
For matrices with few nonzeros, however, the sparse linear solve remains the bottleneck even on GPUs.
Each elimination step performs little computation, which makes factorization memory-bound, and in multifrontal LU the number of fronts that can be processed independently varies widely across assembly-tree levels.
On such matrices, cuDSS, a state-of-the-art GPU sparse direct solver, hides memory latency poorly and reaches only 4.9\% of the DRAM-bandwidth bound even at a batch size of 1024.
We design a GPU multifrontal sparse LU solver for small sparse matrices with a fixed sparsity pattern.
The solver splits a warp to process several fronts at once and shortens the assembly tree to expose more independent fronts per level.
At each level, it selects a kernel based on the front size, the number of fronts, and the batch size, balancing task parallelism across fronts and data parallelism within a front.
On matrices from eight public power networks, its factorization reached 54\% of the DRAM-bandwidth bound at a batch size of 1024.
At a batch size of 256, its factorization and triangular solve were \(13.38\times\) and \(9.13\times\) faster than those of cuDSS, respectively.
It was also faster than cuDSS on 27 of 30 general sparse matrices from SuiteSparse.

\end{abstract}

\ccsdesc[500]{Computing methodologies~Parallel computing methodologies}

\keywords{sparse LU solver, multifrontal LU, GPU}

\maketitle

\section{Introduction}\label{sec:introduction}

\begin{figure}[t]
  \centering
  \includegraphics[width=0.9\columnwidth]{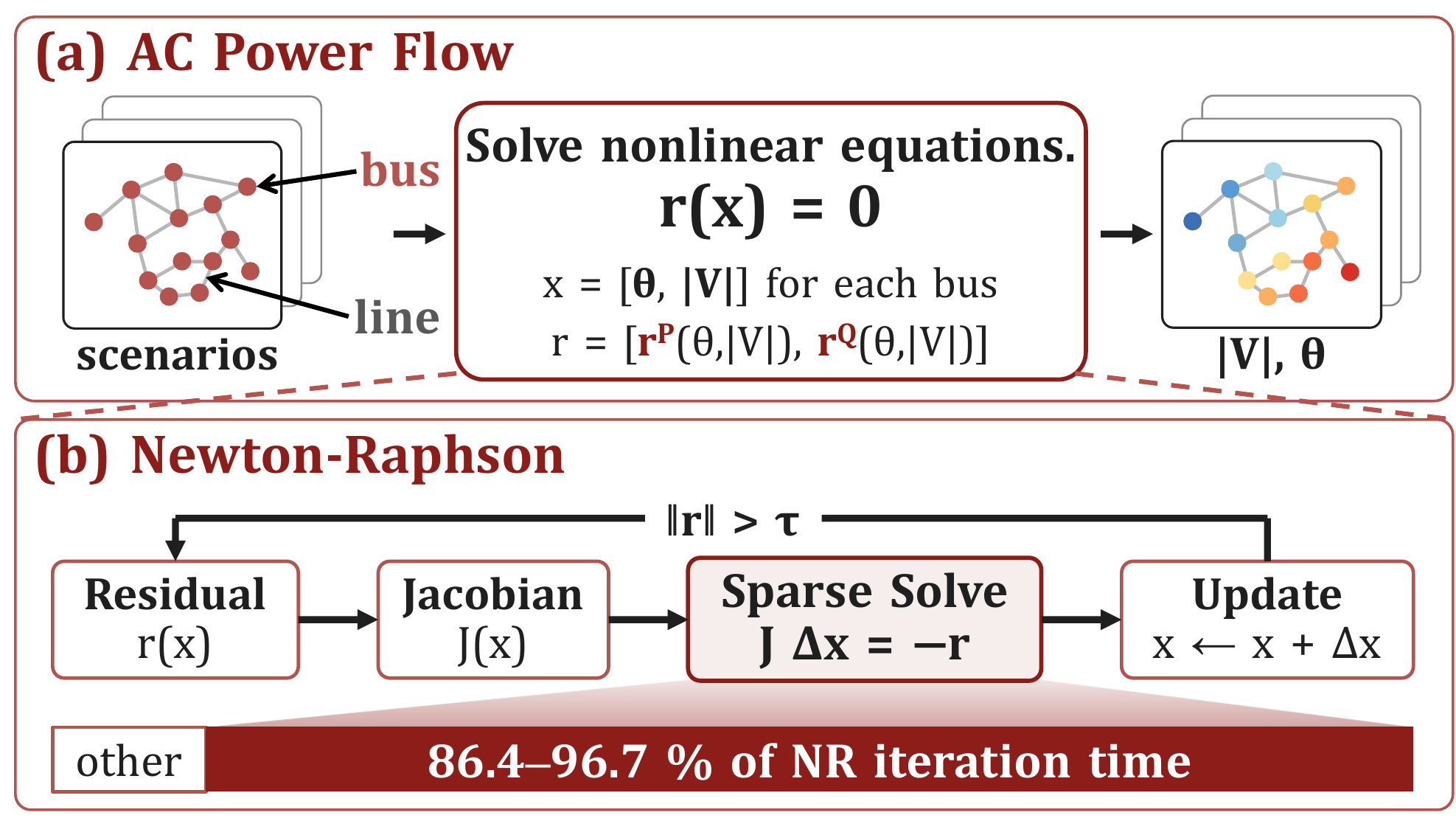}
  \caption{AC power flow and the Newton--Raphson pipeline: (a) AC power flow computes bus voltages for each scenario, and (b) the sparse linear solve dominates the GPU NR time.}
  \label{fig:overview}
\end{figure}

The rapid spread of large AI data centers is driving fast growth in electricity demand, making grid stability assessment, operational optimization, and transmission expansion planning increasingly important.
AC power flow is the core computation underlying these analyses and is solved repeatedly for many operating conditions and demand scenarios.
For large power grids in particular, the efficiency of AC power flow largely determines the overall analysis time.
Solving the nonlinear AC power-flow equations yields the voltage magnitude and phase angle at each bus, as in \figref{fig:overview}(a).
The standard Newton--Raphson (NR) method linearizes these equations and solves the resulting sparse linear system at each iteration.
Scenarios with the same grid topology and bus types share a Jacobian sparsity pattern, so their linear systems can be solved as a batch.
Batching suits workloads that solve many scenarios within a time limit or at high throughput, such as time-series simulation~\cite{dugan2011opendss}, uncertainty analysis~\cite{yu2009probabilistic}, training-data generation for deep learning~\cite{mestav2019bayesian}, and physics-informed neural network training~\cite{kim2025deeplde}.

Each NR iteration consists mainly of the Jacobian computation and sparse linear solve shown in \figref{fig:overview}(b), and even on GPUs the sparse linear solve has been reported as the main bottleneck~\cite{wang2021fastparallel,dorto2021comparing,park2026sable}.
To reduce this bottleneck, one line of work builds dedicated GPU solvers that process the same column of many scenarios together~\cite{zhou2017batchacpf,wang2021fastparallel}.
Because they operate on one column at a time, however, they expose limited data parallelism.
Another line of work adopts cuDSS~\cite{nvidia_cudss_docs}, a state-of-the-art general-purpose GPU sparse direct solver, as in SABLE~\cite{park2026sable}, GPU-Sim2Grid~\cite{donnot2026gpusim2grid}, and ExaPF~\cite{exapf_batch_docs}.
With cuDSS, however, the sparse linear solve still accounts for 86.4--96.7\% of the NR iteration time even for a single scenario.
As Section~\ref{sec:cudss-limitations} shows, this bottleneck persists because cuDSS underutilizes the GPU on power-flow Jacobians: even at large batch sizes, its factorization reaches only about 5\% of the DRAM-bandwidth bound because too few warps are ready to hide memory latency.
Moreover, closed-source cuDSS cannot be adapted to power flow.

\begin{figure}[t]
  \centering
  \includegraphics[width=\columnwidth]{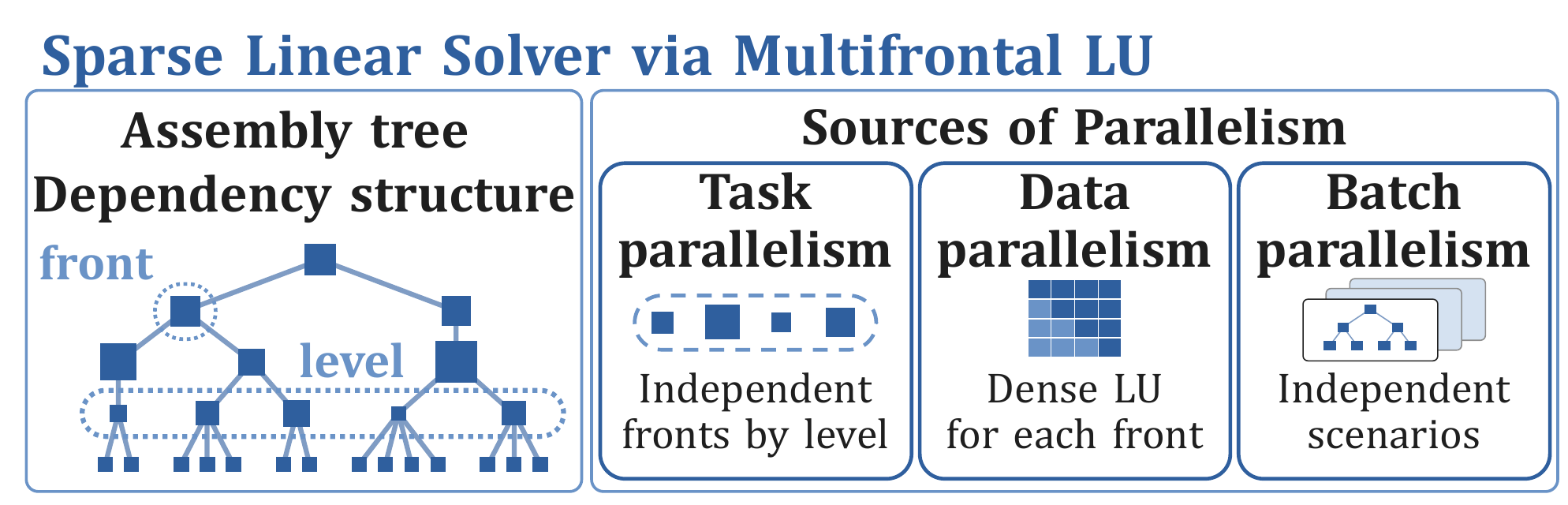}
  \caption{Multifrontal LU exposes parallelism within fronts, across fronts of an assembly tree, and across scenarios.}
  \label{fig:mf-parallelism}
\end{figure}

To address these limitations, we design an open-source GPU sparse linear solver that is specialized for AC power flow.\footnote{The source code of our solver and power-flow system will be open-sourced.}
Existing open-source GPU sparse direct solvers such as GLU~\cite{peng2020glu3}, SuperLU\_DIST~\cite{li2023superludist}, STRUMPACK~\cite{ghysels2022strumpackgpu}, Caracal~\cite{ren2025caracal}, and Trojan Horse~\cite{li2026trojanhorse} mainly exploit parallelism within a single matrix.
In AC power flow, by contrast, all scenarios in a batch share the same sparsity pattern, so their common computation structure also offers parallelism across scenarios.
Our solver builds on multifrontal LU~\cite{davis1997unsymmetric} to exploit both levels of parallelism.
Multifrontal LU organizes the elimination of a sparse matrix into dense matrices called fronts and represents their dependencies as an assembly tree.
As \figref{fig:mf-parallelism} shows, this structure provides data parallelism within a front, task parallelism among independent fronts at the same tree level, and batch parallelism among corresponding fronts of different scenarios.
However, power-flow Jacobians have two properties that make it hard to exploit this parallelism efficiently on GPUs.

\textbf{Challenge 1: Low Arithmetic Intensity.}
Most fronts of power-flow Jacobians are small and have low arithmetic intensity, limiting the benefit of high GPU compute throughput.

\textbf{Challenge 2: Limited, Varying Parallelism.}
Most fronts of power-flow Jacobians lie near assembly-tree leaves, causing parallelism to vary with tree level and batch size and limiting the efficiency of a single GPU execution strategy.

We address these challenges in our solver and integrate it into a high-performance AC power-flow system.
Our contributions are:

\begin{itemize}

\item
\textbf{Power-Flow-Aware Multifrontal Structure.}
Power-grid-based reordering reduces initialization cost, and tallest-child panel merging shortens the assembly tree to raise task parallelism and reduce sparse linear solve time.

\item
\textbf{Efficient GPU Kernels.}
Warp-packing raises lane utilization by processing several small fronts in one warp. Gather-based extend-add assembles parent fronts in shared memory without global atomic updates.

\item
\textbf{Parallelism-Aware Kernel Selection.}
To adapt to the varying parallelism, we select the kernel and the subwarp width, the number of threads per front, according to front size, the number of tasks per level, and batch size.

\item
\textbf{GPU-Accelerated AC Power Flow.}
We integrate our solver into a GPU NR pipeline together with edge-centric Jacobian computation and mixed precision.

\end{itemize}

On an NVIDIA GeForce RTX 3090 with eight public networks, our solver was faster than cuDSS at every evaluated batch size, even for a single linear system.
At a batch size of 256, its FP32 factorization--solve throughput was \(11.98\times\) that of cuDSS in geometric mean.
On 30 general sparse matrices from SuiteSparse~\cite{davis2011collection}, our solver was faster than cuDSS on 27 in FP64 on an NVIDIA A100, by \(1.72\times\) in geometric mean.
Its speedup was largest, \(2.19\times\), on the 13 matrices in which at least 90\% of fronts were small.
With mixed precision, our power-flow system achieved \(26.96\times\) and \(7.71\times\) the peak NR throughput of ExaPF and GPU-Sim2Grid, respectively.
In FP64, the precision both baselines use, these ratios were still \(9.54\times\) and \(2.73\times\).
Even under \(\pm25\%\) load perturbations, the maximum absolute errors of our system against MATPOWER FP64 solutions were \(2.13\times10^{-8}\) per unit (p.u.) in voltage magnitude and \(1.10\times10^{-6}\) degrees in phase angle.

\section{Background}
\label{sec:problem-formulation}

\subsection{AC Power Flow}
\label{subsec:ac-power-flow}

A power grid consists of nodes, called buses, and the transmission lines that connect them.
Given the grid topology and the power and voltage conditions of each bus, the AC power flow problem computes the steady-state complex voltage \(V_i = v_i e^{\mathrm{j}\theta_i}\) of each bus \(i\), where $v_i$ is the voltage magnitude and $\theta_i$ is the phase angle.
The unknown voltage components depend on the bus type~\cite{zimmerman2011matpower}. The reference bus has a fixed voltage magnitude and phase angle. A PV bus, typically a generator bus, specifies its active power and voltage magnitude, leaving only the phase angle unknown. A PQ bus, typically a load bus, specifies its active and reactive power, leaving both the voltage magnitude and phase angle unknown.

AC power flow solves nonlinear equations for these unknowns so that each bus meets its target power conditions.
The bus-admittance matrix \(Y\) gives the bus currents \(I=YV\), so the complex power of bus \(i\) depends on the voltages~\cite{zimmerman2010tn2}:
\begin{equation}
S_i^{\mathrm{calc}}(V)
=
V_i\overline{I_i}
=
P_i^{\mathrm{calc}}+\mathrm{j}Q_i^{\mathrm{calc}}.
\label{eq:complex-power}
\end{equation}
Here, \(P_i^{\mathrm{calc}}\) and \(Q_i^{\mathrm{calc}}\) are the computed active and reactive power, respectively.
With the target complex power \(S_i^{\mathrm{target}}=P_i^{\mathrm{target}}+\mathrm{j}Q_i^{\mathrm{target}}\), the power residual is \(r_i(V)=S_i^{\mathrm{calc}}(V)-S_i^{\mathrm{target}}\).
The unknown voltage components are determined so that the residual is zero at PQ buses and its active-power part is zero at PV buses.

We solve \(B\) scenarios as one batch. Each scenario is an independent AC power flow problem on the same power grid, with its own bus power and voltage conditions.
All scenarios share the grid topology and bus types, and the bus types stay fixed across iterations, so PV--PQ switching is not considered.
The Jacobians of all scenarios therefore share the same size and sparsity pattern, while their numerical values differ across scenarios and iterations~\cite{wang2021fastparallel}.

\subsection{Newton--Raphson Formulation}
\label{subsec:newton-formulation}
Newton--Raphson (NR) is a standard method for systems of nonlinear equations.
At each iteration, it computes the residual and the Jacobian at the current approximate solution, solves the linearized system, and updates the approximation with the correction.

Let \(\mathcal A\) be the set of non-reference buses and \(\mathcal Q\) the set of PQ buses.
For scenario \(b\), NR updates the state vector
\(x_b=(\theta_{b,\mathcal A},\,v_{b,\mathcal Q})\) and evaluates the residual vector
\(r_b(x_b)=(r^P_{b,\mathcal A}(x_b),\,r^Q_{b,\mathcal Q}(x_b))\),
where \(r^P\) and \(r^Q\) are the active- and reactive-power residuals.
Both \(x_b\) and \(r_b\) have dimension \(d=|\mathcal A|+|\mathcal Q|\), the number of unknowns.

At iteration \(k\), NR solves the following linear system with the current Jacobian \(J_b^{(k)}=\partial r_b/\partial x_b\) and updates the state:
\begin{equation}
J_b^{(k)}\Delta x_b^{(k)}=-r_b^{(k)},
\qquad
x_b^{(k+1)}=x_b^{(k)}+\Delta x_b^{(k)}.
\label{eq:power-flow-jacobian}
\end{equation}
\(J_b^{(k)}\) is a \(d\times d\) real sparse matrix,
and each entry is computed by substituting \(Y\) and current voltages into analytic derivatives of the power-flow equations~\cite{zimmerman2010tn2}.
The residual \(r_b^{(k+1)}\) is computed at the new state,
and the scenario has converged when \(\|r_b^{(k+1)}\|_\infty\le\tau=10^{-8}\).
The batch ends when all scenarios converge.

\begin{figure*}[!t]
\centering
\includegraphics[width=0.78\textwidth]{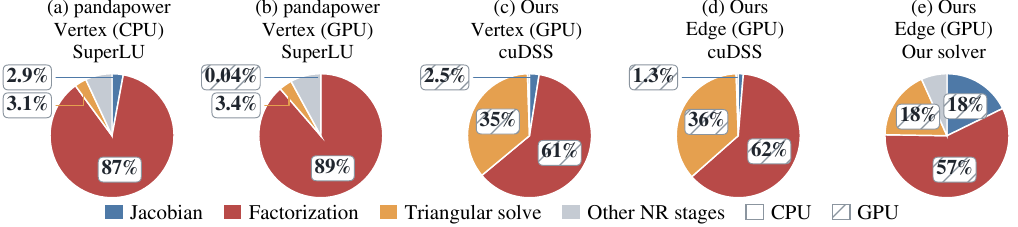}
\caption{NR wall-time breakdown on ACTIVSg 70k at \(B=1\) (a, b) and \(B=256\) (c--e).
Titles list the implementation, Jacobian computation, and linear solver; in (b), our vertex-centric CUDA kernel replaces pandapower's Jacobian computation.}
\label{fig:nr-pipeline-progression}
\end{figure*}

\subsection{Multifrontal LU}
\label{subsec:multifrontal-lu}

We solve the sparse linear system of Section~\ref{subsec:newton-formulation} with multifrontal LU~\cite{davis1997unsymmetric}, which factorizes a sparse matrix through dense frontal matrices, called fronts, and passes intermediate results between fronts.
The analysis phase prepares the elimination ordering and computation structure.
Factorization computes the LU factors \(L\) and \(U\), and triangular solve with them yields the correction \(\Delta x_b^{(k)}\).

\subsubsection{Analysis}
Analysis consists of reordering and symbolic analysis.
Reordering determines the elimination ordering of the variables to reduce fill-in, the nonzeros newly created in \(L\) and \(U\).
Less fill-in means fewer operations and less storage.
Because the ordering also determines the dependencies between operations, reordering affects which operations can be processed independently.

After reordering, symbolic analysis builds the computation structure for factorization and triangular solve from the sparsity pattern of the reordered matrix.
Specifically, it constructs an elimination tree over variables, or matrix columns, then groups the variables to be eliminated together into panels and creates one front for each panel.
The dependencies between fronts form an assembly tree, in which each node is a front and each edge indicates that the result of a child front is passed to its parent front.
Levels are numbered from the root at level 0, and fronts at the same level are independent.

\subsubsection{Factorization}
Factorization computes \(L\) and \(U\) satisfying \(A=LU\) from the values of the coefficient matrix \(A=J_b^{(k)}\); row and column permutations are omitted below.
Using the structure from analysis, each front \(p\) assembles its frontal matrix \(F_p\) from the corresponding entries of \(A\) and the contributions of its children.

Let the pivot variables \(\mathcal P_p\) be the variables eliminated in front \(p\), and the update variables \(\mathcal U_p\) be those that are not eliminated and enter the parent front.
With \(n_p=|\mathcal P_p|\) and \(u_p=|\mathcal U_p|\), the front size is \(f_p=n_p+u_p\). The frontal matrix \(F_p\) and its factorization are
\[
F_p=
\begin{bmatrix}
F_{pp} & F_{pu}\\
F_{up} & F_{uu}
\end{bmatrix},
\qquad
\begin{aligned}
F_{pp} &= L_{pp}U_{pp},\\
L_{up} &= F_{up}U_{pp}^{-1},\;\; U_{pu}=L_{pp}^{-1}F_{pu},\\
C_p &= F_{uu}-L_{up}U_{pu}.
\end{aligned}
\]
The front first factorizes \(F_{pp}\), computes the off-diagonal blocks \(L_{up}\) and \(U_{pu}\) with triangular solves, and computes the contribution block \(C_p\) with a GEMM.
Extend-add adds \(C_p\) to the parent-front entries of the same variables.
Contributions from different children can overlap in the parent front, so a scatter implementation that updates them concurrently can incur write contention.
Once all fronts are processed, \(L\) and \(U\) are ready for triangular solve.

\subsubsection{Triangular Solve}
Triangular solve consists of forward and backward substitution.
Forward substitution solves \(Ly=-r_b^{(k)}\) from the leaves toward the root.
Each front splits its local right-hand side (RHS) into pivot and update parts \(b_p\) and \(b_u\), computes \(y_p=L_{pp}^{-1}b_p\) and \(b'_u=b_u-L_{up}y_p\), stores \(y_p\), and adds \(b'_u\) to the parent RHS.

Backward substitution solves \(U\Delta x_b^{(k)}=y\) from the root toward the leaves.
Each front uses the update-variable solution \(\Delta x_u\) received from its parent to compute \(\Delta x_p=U_{pp}^{-1}(y_p-U_{pu}\Delta x_u)\).
It then passes to each child the entries of \(\Delta x_p\) and \(\Delta x_u\) for the child's update variables.
When backward substitution reaches the leaves, the correction \(\Delta x_b^{(k)}\) is available for the state update in \eqnref{eq:power-flow-jacobian}.

\section{Related Work}
\label{sec:motivation}

\tabref{tab:related-work-comparison} compares how prior work computes the Jacobian and solves the linear system.
\figref{fig:nr-pipeline-progression} shows how the NR time breakdown on ACTIVSg 70k changes as each stage is moved to the GPU or accelerated; we follow this progression below.

\begin{table}[t]
  \centering
  \caption{Jacobian computation and linear solve in power flow}
  \label{tab:related-work-comparison}
  \paperTableStyle
  \newcommand{\rwentry}[2]{#1~\cite{#2}}
  \begin{tabular*}{\columnwidth}{@{\extracolsep{\fill}}lccccc@{}}
    \toprule
     & \multicolumn{2}{c}{Jacobian} & \multicolumn{3}{c}{Linear solver} \\
    \cmidrule(lr){2-3}\cmidrule(lr){4-6}
    \multicolumn{1}{c}{Work} & Scheme & Device & Method & Factor. & Solve \\
    \midrule
    \rwentry{MATPOWER}{zimmerman2011matpower}
      & Edge & CPU & LU3 & CPU & CPU \\
    \rwentry{Roberge et al.}{roberge2017parallelpf}
      & Edge & GPU & Eigen & N/R & CPU \\
    \rwentry{Zhou et al.}{zhou2017batchacpf,zhou2017batchlu}
      & Output\textsuperscript{\(\dagger\)} & GPU & Column LU & GPU & N/R \\
    \rwentry{pandapower}{thurner2018pandapower}
      & Vertex & CPU & SuperLU & CPU & CPU \\
    \rwentry{Su et al.}{su2020fullparallel}
      & Output & GPU & KLU & CPU & CPU \\
    \rwentry{LightSim2Grid}{donnot2020lightsim2grid}
      & Edge & CPU & KLU & CPU & CPU \\
    \rwentry{Wang et al.}{wang2021fastparallel}
      & Vertex & GPU & Column LU & GPU & GPU \\
    \rwentry{D'orto et al.}{dorto2021comparing}
      & Output & GPU & cuSOLVER & GPU & GPU \\
    \rwentry{Kuyumcu et al.}{kuyumcu2024paralleljacobian}
      & Vertex & CPU & Eigen LU & CPU & CPU \\
    \rwentry{SABLE}{park2026sable}
      & Output & GPU & cuDSS & GPU & GPU \\
    \rwentry{ExaPF}{exapf_batch_docs,schanen2020portable}
      & AD & GPU & cuDSS & GPU & GPU \\
    \rwentry{GPU-Sim2Grid}{donnot2026gpusim2grid}
      & Edge & GPU & cuDSS & GPU & GPU \\
    \midrule
    \textbf{Ours}
      & Edge & GPU & Multifrontal LU & GPU & GPU \\
    \bottomrule
  \end{tabular*}

  \paperTableNote{
    N/R: not reported. AD: automatic differentiation. LU3: MATPOWER's sparse LU option.\quad\textsuperscript{\(\dagger\)}Jacobian: \cite{zhou2017batchacpf}; linear solver: \cite{zhou2017batchlu}.\par
  }
\end{table}

\noindent\textbf{GPU Jacobian Computation.}
GPU power-flow studies parallelize Jacobian computation in three ways (\tabref{tab:related-work-comparison}): vertex-centric methods assign a thread to each bus~\cite{wang2021fastparallel}, output-centric methods to each Jacobian nonzero~\cite{zhou2017batchacpf,park2026sable}, and edge-centric methods to each nonzero of \(Y\)~\cite{roberge2017parallelpf}.
Early studies~\cite{roberge2017parallelpf,su2020fullparallel} accelerated Jacobian computation on the GPU but used Eigen~\cite{eigenweb} or KLU~\cite{davis2010klu} on the CPU for the sparse linear solve.
CPU factorization then accounts for 87--89\% of the NR time (\figref{fig:nr-pipeline-progression}(a),(b)).
Offloading only Jacobian computation raises the combined share of factorization and triangular solve from 90\% to 92\%, so the sparse linear solve remains the bottleneck.

\noindent\textbf{Sparse Linear Solvers in GPU Power Flow.}
To reduce this bottleneck, the batch-QR and batch-LU solvers of Zhou et al. process the same Jacobian column of many scenarios in parallel~\cite{zhou2017batchacpf,zhou2017batchlu},
and Wang et al. also parallelize independent columns~\cite{wang2021fastparallel}.
These solvers exploit the multi-scenario nature of power flow,
but because they operate column by column, they expose limited data parallelism.

More recently, cuDSS~\cite{nvidia_cudss_docs}, a general-purpose GPU sparse direct solver, has been adopted for power flow~\cite{donnot2026gpusim2grid,exapf_batch_docs,park2026sable}.
Even when both Jacobian computation and the sparse linear solve run on the GPU with cuDSS, factorization and triangular solve still account for 96\% of the NR time at \(B=256\) (\figref{fig:nr-pipeline-progression}(c)).
Because cuDSS is closed-source, its internals cannot be tailored to power flow.

\noindent\textbf{General-Purpose GPU Sparse Direct Solvers.}
Existing GPU sparse direct solvers mainly exploit parallelism within a single matrix.
GLU~\cite{peng2020glu3} processes independent columns in parallel, and SuperLU\_DIST~\cite{li2023superludist} and STRUMPACK~\cite{ghysels2022strumpackgpu} use dense operations through supernodal and multifrontal methods, respectively.
PanguLU~\cite{fu2023pangulu} and SnuSOLVER~\cite{kim2025snusolver} improve scalability by optimizing work distribution and communication on distributed systems, and Caracal~\cite{ren2025caracal} improves execution efficiency through GPU-resident factorization and lightweight scheduling.
Because individual tasks are too small to fill the GPU, Trojan Horse~\cite{li2026trojanhorse} batches different types of tasks from the factorization of a single matrix.
The batched solver of SuperLU\_DIST~\cite{boukaram2024batchedsuperlu} reorders each system separately and factorizes them as one block-diagonal matrix.

\noindent\textbf{Our Approach.}
We propose a GPU sparse LU solver that analyzes the sparsity pattern shared by the scenarios once and is optimized for the many small fronts of power-flow Jacobians.
With our solver integrated into a GPU NR pipeline that runs the entire NR process on the GPU, the share of the sparse linear solve in the total NR time fell from 98\% with cuDSS to 75\%, as \figref{fig:nr-pipeline-progression}(d) and (e) show.

\section{Motivation and Challenges}
\label{sec:challenges}

\subsection{Limitations of cuDSS}
\label{sec:cudss-limitations}

\begin{figure}[t]
  \centering
  \includegraphics[width=0.8\columnwidth]{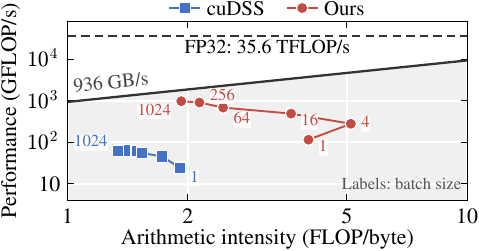}
  \caption{FP32 factorization roofline of cuDSS and our solver on the RTX 3090, geometric mean over eight networks, labeled by batch size.
  The \(B = 1024\) points exclude ACTIVSg 70k.}
  \label{fig:roofline}
\end{figure}

Because of its low arithmetic intensity, the numerical factorization of power-flow Jacobians is bounded by DRAM bandwidth in the roofline model, yet cuDSS falls far short of it.
\figref{fig:roofline} plots FP32 factorization performance on the roofline model for \(B = 1\)--\(1024\).
cuDSS's arithmetic intensity is 1.3--1.9 FLOP/byte, below the RTX 3090 ridge point of about 38; even at \(B = 1024\), it reached 4.9\% of the bandwidth bound, versus 54\% for our solver.

\begin{table}[t]
  \centering
  \caption{Nsight Compute metrics of FP32 factorization on PEGASE 9241}
  \label{tab:ncu-batch}
  \paperTableStyle
  \begin{tabular*}{\columnwidth}{@{\extracolsep{\fill}}lcccccccc@{}}
    \toprule
    & \multicolumn{4}{c}{cuDSS} & \multicolumn{4}{c}{Ours} \\
    \cmidrule(lr){2-5} \cmidrule(lr){6-9}
    \multicolumn{1}{c}{Metric \(\backslash\) \(B\)} & 1 & 16 & 256 & 1024 & 1 & 16 & 256 & 1024 \\
    \midrule
    SM utilization (\%) & 51 & 84 & 98 & 99 & 23 & 64 & 93 & 98 \\
    Issue active (\%) & 25 & 24 & 20 & 19 & 20 & 31 & 49 & 52 \\
    Achieved occupancy (\%) & 37 & 32 & 27 & 26 & 32 & 34 & 52 & 52 \\
    Eligible warps per scheduler & 0.4 & 0.3 & 0.2 & 0.2 & 0.3 & 0.6 & 1.0 & 1.1 \\
    Instructions per system (M) & 35.2 & 19.7 & 15.1 & 14.9 & 8.6 & 3.4 & 2.7 & 2.6 \\
    DRAM throughput (GB/s) & 13 & 38 & 44 & 48 & 27 & 140 & 442 & 505 \\
    Achieved GFLOP/s & 22 & 48 & 55 & 59 & 141 & 480 & 906 & 1\,010 \\
    Bandwidth bound (\%) & 1.4 & 4.1 & 4.7 & 5.1 & 2.9 & 15 & 47 & 54 \\
    \textit{Long scoreboard} (\%) & 42 & 55 & 59 & 59 & 14 & 17 & 22 & 23 \\
    \bottomrule
  \end{tabular*}
  \paperTableNote{GFLOP/s, defined as in Fig.~\ref{fig:roofline}, is the FP32 operations executed by the factorization kernels, counted by NCU with FMA as two, divided by their total kernel time.}
\end{table}

GPU execution metrics from Nsight Compute (NCU)~\cite{nvidia_nsight_compute_profiling_guide} show that low streaming multiprocessor (SM) utilization limited performance at small batch sizes, and insufficient latency hiding limited it at large batch sizes.
For PEGASE 9241 in \tabref{tab:ncu-batch}, increasing \(B\) from 1 to 16 raised \textit{SM utilization} from 51\% to 84\% and the \textit{achieved GFLOP/s} by \(2.2\times\).
At \(B \geq 256\), in contrast, \textit{SM utilization} reached 98--99\%, but performance was only \(1.1\)--\(1.2\times\) that at \(B = 16\) because too few warps were ready to hide memory latency.
\textit{Achieved occupancy} stayed at 26--27\%, \textit{eligible warps} per scheduler at 0.2, and \textit{issue active} at 19--20\%.
Although 59\% of the stalls were \textit{long scoreboard} stalls on global-memory accesses, \textit{DRAM throughput} was only about 5\% of peak, so memory latency, not bandwidth, limited performance.

To relate these limitations to the structure of power-flow Jacobians, we focus on the dense blocks formed in sparse factorization.
Sparse direct solvers generally factorize in units of dense blocks such as fronts or supernodes.
The sparsity pattern and the elimination ordering determine the size and distribution of these blocks and thus affect the parallelism and efficiency of the computation.
The internal implementation of cuDSS is not public, but it uses METIS-based reordering by default~\cite{nvidia_cudss_docs}.
We therefore approximate the dense-block structure of cuDSS by reordering the Jacobian graph with METIS and then forming fronts with STRUMPACK's relaxed panel merging, described in Section~\ref{sec:method-panel-merging}.
Based on these fronts, we examine two structural properties of power-flow Jacobians.

\subsection{Challenge 1: Low Arithmetic Intensity}
\label{sec:memory-bound}

\begin{figure}[t]
  \centering
  \includegraphics[width=0.95\columnwidth]{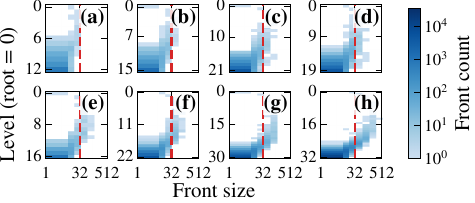}
  \caption{Front sizes per assembly-tree level with Jacobian-graph METIS and relaxed panel merging: (a)--(d) PEGASE 1354, 2869, 8387, and 9241; (e)--(h) ACTIVSg 2000, 10k, 25k, and 70k. Color: front count; dashed line: \(f_p=32\).}
  \label{fig:front-distribution}
\end{figure}

\figref{fig:front-distribution} shows the front sizes of the eight power-flow Jacobians per assembly-tree level.
The first property of power-flow Jacobians is that most fronts are small.
Small fronts, those of size at most 32, account for 97.2--99.9\% of all fronts.
The geometric mean of the per-network average front size is 6.66, smaller than 37.69 under the same conditions for the 30 SuiteSparse~\cite{davis2011collection} matrices in Section~\ref{sec:results-generality}.

Such small fronts lead to low arithmetic intensity.
Eliminating the \(n_p\le f_p\) pivots of a front takes \(O(n_pf_p^2)\) operations
on \(O(f_p^2)\) data.
With cuDSS at \(B=1\), the geometric-mean arithmetic intensity was \(6.40\) FLOP/byte for the SuiteSparse matrices, \(3.35\times\) the \(1.91\) of power-flow Jacobians.
Small fronts also increase the share of synchronization cost.
LU factorization has data dependencies between pivots,
so the threads that process one front must synchronize after each pivot.
In a small front, each pivot involves little computation, so synchronization takes a larger share of execution time.

The first challenge is therefore that \emph{most fronts are small and have low arithmetic intensity, so memory traffic and synchronization take a large share of the execution time, which the high compute throughput of GPUs alone cannot reduce}.

\subsection{Challenge 2: Limited, Varying Parallelism}
\label{sec:limited-parallelism}

The second property is that \emph{task parallelism varies greatly across assembly-tree levels}.
Because a parent front can be processed only after its children have been factorized,
GPU multifrontal solvers such as STRUMPACK process the assembly tree level by level toward the root, running the fronts of each level concurrently~\cite{ghysels2022strumpackgpu}.
Thus, if level \(\ell\) has \(N_\ell\) fronts, it provides \(N_\ell B\) independent tasks at batch size \(B\).
In \figref{fig:front-distribution}, 86.4--89.2\% of all fronts lie in the three levels nearest the leaves, and only 10.8--13.6\% in the remaining levels.
In the remaining levels, the average front size is 10--23, and the maximum reaches 38--266.
These levels offer less task parallelism, while larger fronts provide more data parallelism.

In particular, at \(B = 1\), each of the 10--23 consecutive levels starting from the root has fewer independent tasks than the 82 SMs of the RTX 3090, so some SMs stay idle.
As the batch size grows, the number of independent tasks increases at every level, but the difference in front counts between levels remains.

The second challenge is therefore that \emph{the available parallelism varies with level and batch size, making it difficult for a single execution strategy to use the GPU efficiently}.

\section{Method}\label{sec:method}

This section first presents the three parts of our GPU multifrontal LU solver specialized for AC power flow.
The analysis phase in Section~\ref{sec:symbolic-analysis} reduces the reordering cost and the assembly-tree height.
The numerical kernels in Section~\ref{sec:method-kernel-design} reduce the memory traffic and synchronization of the small fronts in Section~\ref{sec:memory-bound}, and kernel selection in Section~\ref{sec:method-selection} adapts to the parallelism of Section~\ref{sec:limited-parallelism}, which varies with level and batch size.
Section~\ref{sec:method-system} then integrates the solver into our power-flow system, a complete GPU NR pipeline.

\subsection{Analysis Phase}
\label{sec:symbolic-analysis}

\begin{figure}[t]
  \centering
  \includegraphics[width=0.9\columnwidth]{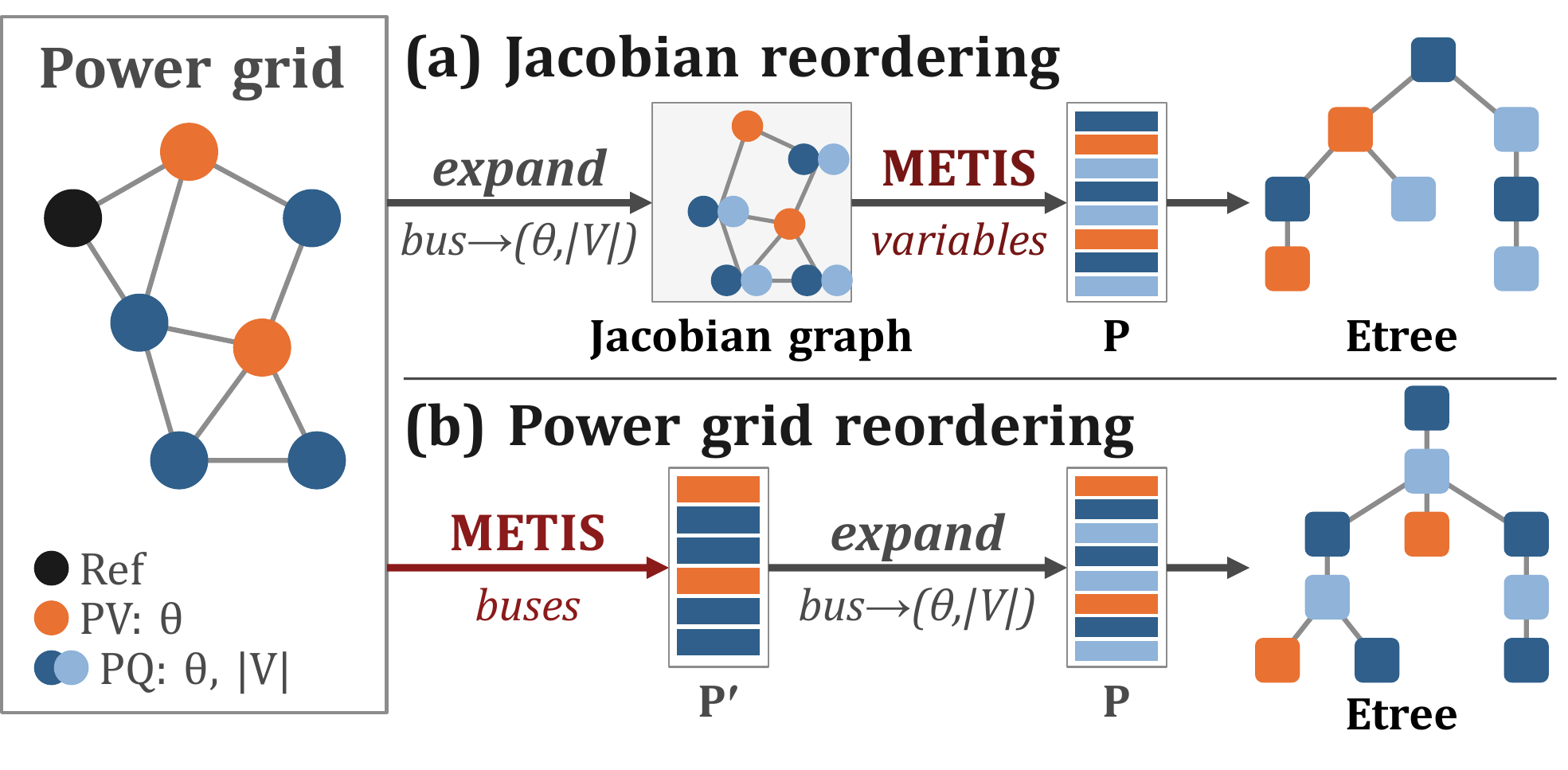}
  \caption{Reordering graphs: (a) Jacobian graph over variables; (b) proposed power-grid graph over buses.}
  \label{fig:reordering}
\end{figure}

As described in Section~\ref{subsec:multifrontal-lu}, analysis is performed before factorization and solve and consists of reordering and symbolic analysis.

\subsubsection{Power-Grid-Based Reordering}
\label{sec:method-reordering}

Reordering computes a permutation \(P\) that determines fill-in and elimination dependencies.
General-purpose GPU sparse direct solvers such as STRUMPACK, SuperLU\_DIST, and cuDSS apply METIS-based reordering to a graph whose vertices are the variables of the Jacobian, as in \figref{fig:reordering}(a).
METIS nested dissection~\cite{karypis1998metis,george1973nesteddissection} recursively partitions the graph to reduce fill-in and expose parallelism, but the reordering itself is costly.
With Jacobian-graph reordering, analysis takes about \(7.6\times\) as long as one factorization and triangular solve at \(B=256\) on the eight networks.
Reordering accounts for 75\% of this time.
Analysis is a one-time cost amortized across scenarios, but when few scenarios are solved, it increases initialization latency.

A clue to reducing this reordering cost lies in the structural redundancy of the Jacobian graph.
The Jacobian graph represents each PV bus with one vertex and each PQ bus with two, so in geometric mean it has \(1.84\times\) as many vertices as the power-grid graph, whose vertices are the non-reference buses.
However, the two variables of a PQ bus have the same neighbors outside the bus, so METIS merges them into one through graph compression.
Indeed, in the permutation \(P\) computed by METIS, the share of same-bus variables placed consecutively was 98.99--99.92\%.
In other words, METIS compares the adjacency lists of all vertices to rediscover a grouping that the bus types already determine.
To avoid this redundant work, our solver applies METIS directly to the power-grid graph, as in \figref{fig:reordering}(b).
It first computes a permutation \(P'\) on the power-grid graph and then expands it so that the variables of each bus are placed consecutively, yielding the final permutation \(P\).
This shrinks the input graph of METIS and removes the adjacency-list comparisons that graph compression performs to rediscover same-bus variables.
The expanded permutation keeps the nested-dissection separators of the power-grid graph: Jacobian entries couple only variables of the same or adjacent buses, so the variables of separator buses also separate the Jacobian graph.

\subsubsection{Tallest-Child Panel Merging}
\label{sec:method-panel-merging}

After reordering, symbolic analysis merges the columns of the elimination tree into panels to form fronts and builds the assembly tree from their dependencies.
Fronts at the same level can run in parallel, but levels run in sequence.
The number of sequential steps therefore equals the height of the assembly tree, which panel merging determines.

\begin{figure}[t]
  \centering
  \includegraphics[width=0.85\columnwidth]{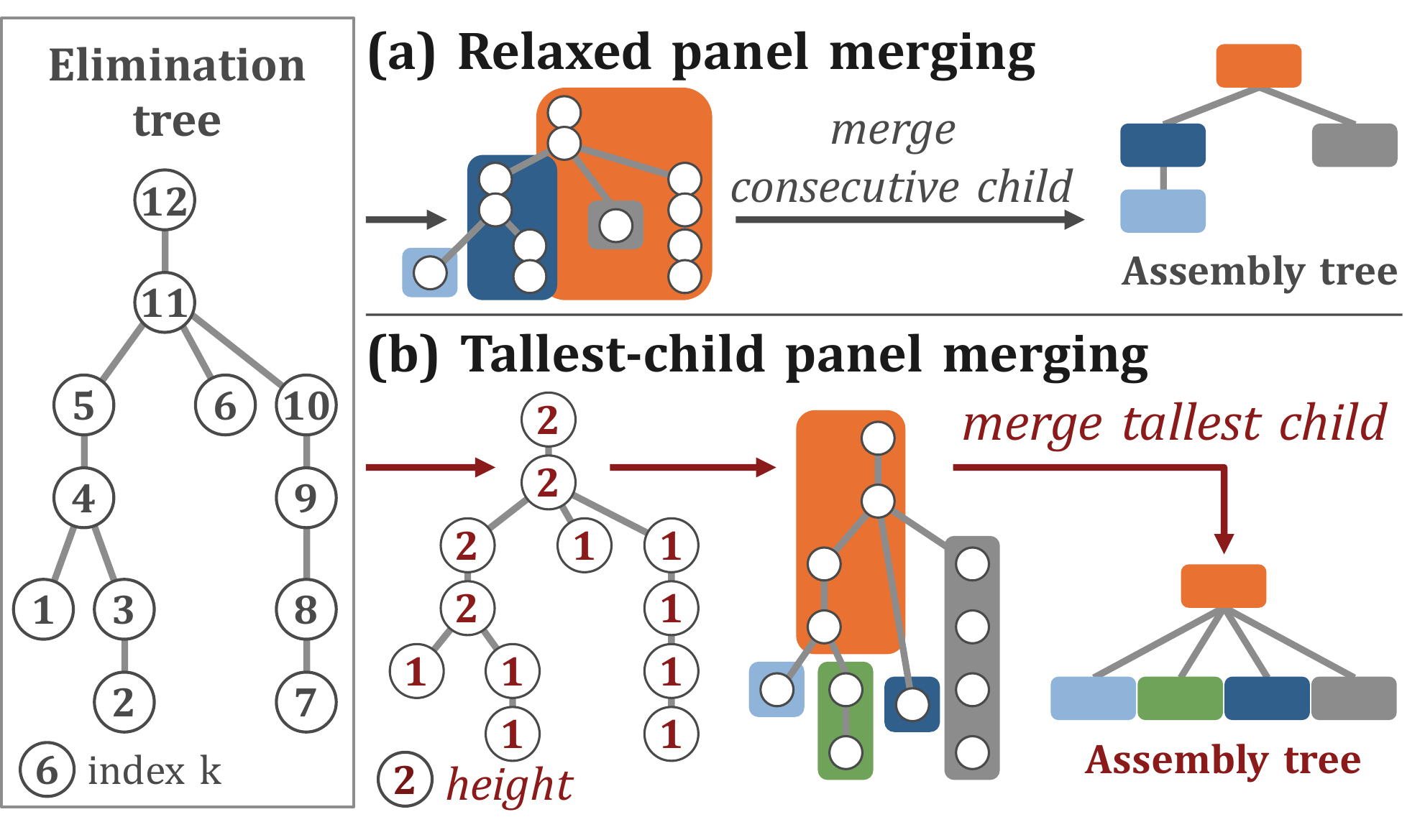}
  \caption{Panel merging from the elimination tree to the assembly tree: (a) relaxed; (b) tallest-child.}
  \label{fig:panel-merging}
\end{figure}

The relaxed panel merging of STRUMPACK merges each column with its consecutive child in the elimination ordering, as in \figref{fig:panel-merging}(a)~\cite{strumpack_symbolic}.
Because this rule ignores subtree heights, it can produce an unnecessarily tall assembly tree.
To address this, we propose tallest-child panel merging, which selects the child to merge based on subtree height.
In \figref{fig:panel-merging}, column 11 is merged with its tallest child, column 5, instead of column 10. This reduces the tree height from 3 to 2 and lets the four fronts below the root run in parallel.
Merging column 5 instead of column 10 is equivalent to eliminating the subtree of column 5 after those of columns 6 and 10.
Because sibling subtrees do not depend on each other, the elimination tree and the nonzeros of \(L\) and \(U\) do not change.

\begin{algorithm}[t]
  \caption{Subtree Heights for Tallest-Child Panel Merging}
  \label{alg:panel-height}
  \begin{algorithmic}[1]
    \Require Elimination tree, columns in the elimination ordering, maximum panel width $N_{\max}=32$
    \Ensure Subtree height $h(v)$ of every column $v$
    \For{each column $v$ in the elimination ordering}
      \State $t\gets$ child of $v$ with the largest $h$; \ $a\gets h(t)$ ($0$ if none)
      \State $b\gets$ largest $h$ among the other children ($0$ if none)
      \If{$a>b$ and $m(t)<N_{\max}$}
        \State $h(v)\gets a$; \ $m(v)\gets m(t)+1$ \Comment{$t$ joins the panel of $v$}
      \Else
        \State $h(v)\gets\max(a,b)+1$; \ $m(v)\gets1$ \Comment{new panel at $v$}
      \EndIf
    \EndFor
  \end{algorithmic}
\end{algorithm}

\algorithmref{alg:panel-height} processes each column \(v\) starting from the leaves and computes \(h(v)\), the height of the subtree rooted at the panel containing \(v\).
A leaf has height 1.
Let \(t\) be the tallest child, \(a\) its height, and \(b\) the maximum height among the other children.
If there is only one tallest child, that is, \(a>b\), merging \(t\) with \(v\) keeps \(h(v)=a\) instead of increasing the subtree height to \(a+1\).
Therefore, if \(a>b\) and the panel of \(t\) has room, the two are merged; otherwise, a new panel starts at \(v\) and \(h(v)=\max(a,b)+1\).
The number of columns in a panel is tracked as \(m(v)\) and limited to \(N_{\max}=32\) to match the range \(n_p\le32\) handled by the large kernel in Section~\ref{sec:method-selection}.
However, columns with different nonzero structures can then share a front and store zeros in rows they do not occupy, increasing the operation count of factorization and triangular solve.

\subsection{Numerical Kernels}
\label{sec:method-kernel-design}

During numerical factorization and triangular solve, our solver applies warp-packing and on-chip memory optimization to the small fronts described in Section~\ref{sec:memory-bound}.
For large fronts, it uses CTA-per-front execution, in which one CTA (thread block) handles one front.
On-chip memory optimization keeps small-front data in shared memory and each thread's reused values in registers, reducing global-memory accesses.
Gather-based extend-add reduces memory traffic during factorization by eliminating global atomic updates.

\subsubsection{Warp-Packing for Small Fronts}
\label{sec:method-front-sizes}

As Sections~\ref{sec:memory-bound} and~\ref{sec:limited-parallelism} show, each small front of a power-flow Jacobian has little internal data parallelism, but most fronts lie near the leaves, where many independent fronts provide abundant task parallelism.
Yet STRUMPACK uses a CTA of at least 64 threads per front~\cite{ghysels2022strumpackgpu}.
Batched kernels for tiny matrices of a single size place several matrices in one CTA~\cite{abdelfattah2018tiny}, but MAGMA's variable-size batched LU, which STRUMPACK uses for small fronts, still assigns one CTA per front, only with fewer threads~\cite{abdelfattah2024magma}.
CTA-per-front execution assigns excess threads to small fronts, leaving lanes idle and making CTA synchronization costly relative to the small amount of computation per pivot.

Our solver therefore applies \emph{warp-packing} to both factorization and triangular solve, dividing a warp into subwarps and assigning one independent front to each subwarp.
Each lane of a subwarp handles one row of a front, so each front is initially assigned the smallest subwarp width \(w\in\{4,8,16,32\}\) that covers its \(f_p\) rows.
Fewer lanes thus stay idle, and one warp can process up to \(32/w\) fronts.
One warp instruction then applies to several fronts, reducing warp instructions per front.
Because one subwarp processes the entire front, it synchronizes within the warp, not across a CTA.
Warp-packing therefore applies only to fronts with \(f_p\le32\), whereas STRUMPACK and MAGMA use the pivot-block criterion \(n_p\le32\).
To avoid too few warps when independent fronts are scarce, Section~\ref{sec:method-selection} selects the kernel and subwarp width by task parallelism.

\subsubsection{Gather-Based Extend-Add}
\label{sec:method-gather}

As described in Section~\ref{subsec:multifrontal-lu}, concurrent updates from different children to the same parent-front entry cause write contention.
One way to avoid this is to execute the extend-add of each child sequentially, but this limits parallelism across children.
SuperLU\_DIST instead processes them in parallel with global-memory atomic adds, like the scatter in lines~\ref{alg:extend-add:scatter-first}--\ref{alg:extend-add:scatter-last} of \algorithmref{alg:extend-add}~\cite{boukaram2024batchedsuperlu}.
However, each global atomic add is a read--modify--write in the memory system, increasing memory traffic.

A common CUDA optimization for reducing the cost of global atomic adds is CTA-local aggregation using shared-memory atomics~\cite{sakharnykh2015histogram}, as in the shared scatter in lines~\ref{alg:extend-add:shared-first}--\ref{alg:extend-add:shared-last} of \algorithmref{alg:extend-add}.
It first accumulates contributions within a CTA with shared-memory atomic adds and then performs only one global atomic add per accumulated position per CTA, reducing the number of global atomic adds.
Without thread block clusters, however, each CTA keeps its partial sums in a separate shared-memory buffer.
When multiple CTAs update the same parent-front entry, shared scatter still requires global atomic adds to combine their partial sums.

To eliminate global atomic updates to the parent front, our solver uses the gather-based extend-add in lines~\ref{alg:extend-add:gather-first}--\ref{alg:extend-add:gather-last} of \algorithmref{alg:extend-add}.
Each child stores its contribution in a separate global-memory buffer region, avoiding write conflicts.
The parent-front threads then gather and accumulate these contributions in shared memory, using shared-memory atomic adds for entries mapped to the same location.
Because most fronts fit entirely in shared memory, as shown in Section~\ref{sec:memory-bound}, the same threads can factorize them in place without updating the parent front in global memory.
With warp-packing, one subwarp assembles and factorizes each small front and stores its contribution.
If a front exceeds shared-memory capacity, multiple CTAs gather its contributions in parts without global atomic adds.
For extend-add, scatter must keep every front in global memory as a dense \(f_p\times f_p\) array for children to add into, whereas gather needs only the contribution blocks there.
Counting the LU factors, which scatter keeps in that array, both schemes store \(f_p^2=n_p(2f_p-n_p)+u_p^2\) entries per front.
Gather adds only a larger position table \(\pi_c(i)\) shared by all scenarios, and our solver further reuses the storage of contribution blocks with disjoint lifetimes.

\begin{algorithm}[t]
  \caption{Extend-Add of Child $c$ into Parent $p$}
  \label{alg:extend-add}
  \begin{algorithmic}[1]
    \Require $i$: an entry (row, column) of contribution block $C_c$
    \Require $\pi_c(i)$: entry of front $p$ to which $C_c[i]$ is added
    \Require $G_x$, $S_x$: data of front $x$ in global and shared memory
    \Require $\tilde S_p$: CTA-local partial sums for front $p$ in shared memory
    \Statex \textbf{Scatter}: child
    \State\label{alg:extend-add:scatter-first} $C_c\gets\mathrm{Factorize}(S_c)$
    \State\label{alg:extend-add:scatter-last} $\mathrm{atomicAdd}(G_p[\pi_c(i)],\,C_c[i])$ \Comment{global}
    \Statex \textbf{Shared scatter}: child CTA
    \State\label{alg:extend-add:shared-first} $C_c\gets\mathrm{Factorize}(S_c)$
    \State $\mathrm{atomicAdd}(\tilde S_p[\pi_c(i)],\,C_c[i])$ \Comment{shared}
    \State $K\gets\{\pi_c(i)\}$ over the children $c$ in the CTA \Comment{destinations}
    \State\label{alg:extend-add:shared-last} $\mathrm{atomicAdd}(G_p[k],\,\tilde S_p[k])$ for each $k\in K$ \Comment{global}
    \Statex \textbf{Gather}: parent
    \State\label{alg:extend-add:gather-first} $\mathrm{atomicAdd}(S_p[\pi_c(i)],\,G_c[i])$ \Comment{shared}
    \State $C_p\gets\mathrm{Factorize}(S_p)$
    \State\label{alg:extend-add:gather-last} $G_p\gets C_p$ \Comment{global store, read by $p$'s parent}
  \end{algorithmic}
\end{algorithm}

\subsection{Parallelism-Aware Kernel Selection}
\label{sec:method-selection}

Section~\ref{sec:method-front-sizes} introduced warp-packing for small fronts and CTA-per-front execution for large fronts.
Hereafter, we call the former the small kernel and the latter the large kernel, which is designed for fronts with \(n_p\le32\). With \(w=32\), the small kernel assigns one warp per front without packing.
However, as shown in Section~\ref{sec:limited-parallelism}, the available parallelism varies with assembly-tree level and batch size.
Near the leaves, many small fronts provide ample task parallelism; near the root, fronts are few but relatively large, providing more data parallelism within each front.
At levels with sufficient task parallelism, the small kernel suits small fronts and the large kernel suits large fronts.
When task parallelism is insufficient, the large kernel exposes more data parallelism by assigning multiple warps to each front.
A larger batch size also increases the number of independent tasks at every level and thus compensates for limited task parallelism.
Our solver therefore selects the kernel and subwarp width per level from both the number of tasks and front sizes.

\begin{algorithm}[t]
  \caption{Kernel Selection for Level $\ell$}
  \label{alg:kernel-selection}
  \begin{algorithmic}[1]
    \Require Fronts $\mathcal{F}_\ell$ of level $\ell$ and batch size $B$
    \Require SM count $N_{\mathrm{SM}}$ and maximum resident warps per SM $W_{\mathrm{SM}}^{\max}$
    \State $T_\ell\gets|\mathcal{F}_\ell|B$
    \State $W\gets N_{\mathrm{SM}}W_{\mathrm{SM}}^{\max}$
    \If{$T_\ell\leq\tau_{\mathrm{task}} N_{\mathrm{SM}}$}\label{alg:sel-task-check}
      \State Run every front with the large kernel
    \Else
      \State Group small fronts into $\mathcal{F}_w$ by the minimum fitting width $w$
      \For{$w=4,8,16$ in this order}
        \If{$\lceil |\mathcal{F}_w|B/(32/w)\rceil<W$}
          \State Merge $\mathcal{F}_w$ into $\mathcal{F}_{2w}$; clear $\mathcal{F}_w$
        \EndIf
      \EndFor
      \For{$w\in\{4,8,16,32\}$ with $\mathcal{F}_w\neq\emptyset$}
        \State Launch a small kernel for $\mathcal{F}_w$ with width $w$
      \EndFor
      \State Run large fronts with the large kernel
    \EndIf
  \end{algorithmic}
\end{algorithm}

Here, a task is the factorization or triangular solve of one front for one scenario, and both phases select kernels and subwarp widths in the same way.
If \(\mathcal{F}_\ell\) is the set of fronts at level \(\ell\), the number of independent tasks in each phase at batch size \(B\) is \(T_\ell=|\mathcal{F}_\ell|B\), which equals \(N_\ell B\) in Section~\ref{sec:limited-parallelism}.
\algorithmref{alg:kernel-selection} shows how the kernel and the subwarp width \(w\) are selected.
It first compares \(T_\ell\) with a fixed multiple of the SM count \(N_{\mathrm{SM}}\) to decide whether task parallelism is sufficient.
If \(T_\ell\leq\tau_{\mathrm{task}}N_{\mathrm{SM}}\), it selects the large kernel for every front regardless of size.
The threshold multiplier \(\tau_{\mathrm{task}}\) is set empirically to 4, which ran within 1.3\% of the best value at every tested batch size.
If task parallelism is sufficient, it applies the small kernel to fronts with \(f_p\leq32\) and the large kernel to the rest.
For the small kernel, each front starts from the size-based subwarp width of Section~\ref{sec:method-front-sizes}, and narrower widths pack more tasks into one warp, leaving fewer warps in total.
The algorithm therefore checks the widths \(w=4,8,16\) in turn.
If the fronts at width \(w\) would occupy fewer warps than the maximum number of resident warps \(W=N_{\mathrm{SM}}W_{\mathrm{SM}}^{\max}\), they are moved to width \(2w\) so that more warps are available to hide the memory latency discussed in Section~\ref{sec:cudss-limitations}.

\begin{table}[t]
  \centering
  \caption{Eight public networks in MATPOWER v2 case format}
  \label{tab:test-systems}
  \paperTableStyle
  \begin{tabular*}{\columnwidth}{@{\extracolsep{\fill}}ccc@{\hspace{8pt}}ccc@{}}
    \toprule
    \multicolumn{3}{c}{PEGASE} & \multicolumn{3}{c}{ACTIVSg} \\
    \cmidrule(lr){1-3}\cmidrule(lr){4-6}
    Case & Buses & Branches & Case & Buses & Branches \\
    \midrule
    1354 & 1\,354 & 1\,991  & 2000 & 2\,000  & 3\,206  \\
    2869 & 2\,869 & 4\,582  & 10k  & 10\,000 & 12\,706 \\
    8387 & 8\,387 & 14\,561 & 25k  & 25\,000 & 32\,230 \\
    9241 & 9\,241 & 16\,049 & 70k  & 70\,000 & 88\,207 \\
    \bottomrule
  \end{tabular*}
\end{table}

\begin{table*}[t]
  \centering
  \caption{End-to-end power-flow latency at \(B=1\) and peak NR throughput}
  \label{tab:end-to-end}
  \paperTableStyle
  \scriptsize
  \setlength{\tabcolsep}{1.5pt}%
  \begin{tabular*}{\textwidth}{@{\extracolsep{\fill}}l*{16}{r}@{}}
    \toprule
    & \multicolumn{8}{c}{Latency at \(B=1\) (ms)} & \multicolumn{8}{c}{Peak NR throughput (scenarios/s)} \\
    \cmidrule(lr){2-9}\cmidrule(l){10-17}
    & \multicolumn{4}{c}{PEGASE} & \multicolumn{4}{c}{ACTIVSg} & \multicolumn{4}{c}{PEGASE} & \multicolumn{4}{c}{ACTIVSg} \\
    \cmidrule(lr){2-5}\cmidrule(lr){6-9}\cmidrule(lr){10-13}\cmidrule(l){14-17}
    Implementation & 1354 & 2869 & 8387 & 9241 & 2000 & 10k & 25k & 70k & 1354 & 2869 & 8387 & 9241 & 2000 & 10k & 25k & 70k \\
    \midrule
    MATPOWER~\cite{zimmerman2011matpower}
      & 13.78 & 37.46 & 56.99 & 122.80 & 19.49 & 91.61 & 246.58 & 1\,955.24
      & 500 & 147 & 92 & 40 & 334 & 53 & 15 & 2 \\
    pandapower~\cite{thurner2018pandapower}
      & 15.31 & 46.49 & 73.78 & 163.38 & 21.43 & 112.18 & 306.23 & 1\,534.74
      & 440 & 133 & 67 & 29 & 297 & 44 & 16 & 3 \\
    LightSim2Grid~\cite{donnot2020lightsim2grid}
      & 2.31 & 6.87 & 15.72 & 27.62 & 5.43 & 21.59 & 64.30 & 365.77
      & 5\,975 & 1\,268 & 603 & 223 & 1\,494 & 289 & 71 & 15 \\
    \addlinespace[2pt]
    ExaPF~\cite{exapf_batch_docs,schanen2020portable}
      & 23.85 & 37.55 & 145.49 & 208.43 & 28.14 & 124.88 & 336.85 & 970.18
      & 4\,302 & 939 & 287 & 113 & 2\,653 & 338 & 173 & 31 \\
    GPU-Sim2Grid~\cite{donnot2026gpusim2grid}
      & 35.05 & 48.70 & 91.40 & 105.67 & 41.52 & 104.19 & 217.65 & 597.95
      & 11\,436 & 3\,258 & 2\,102 & 919 & 5\,245 & 1\,264 & 425 & 70 \\
    Ours (cuDSS)
      & 16.37 & 22.88 & 43.66 & 49.69 & 19.87 & 48.02 & 101.92 & 274.82
      & 12\,536 & 3\,611 & 2\,186 & 1\,016 & 5\,645 & 1\,230 & 402 & 70 \\
    Ours (cuDSS)\(^\dagger\)
      & 16.17 & 22.41 & 42.53 & 47.95 & 19.28 & 47.46 & 98.08 & 263.21
      & 14\,666 & 4\,614 & 2\,139 & 1\,186 & 8\,042 & 1\,266 & 410 & 76 \\
    Ours
      & 2.81 & 6.08 & 12.93 & 18.11 & 5.45 & 15.48 & 37.31 & 116.57
      & 32\,878 & 9\,371 & 5\,626 & 2\,469 & 13\,761 & 3\,187 & 1\,122 & 205 \\
    Ours\(^\dagger\)
      & \textbf{2.19} & \textbf{4.57} & \textbf{11.73} & \textbf{14.48} & \textbf{4.21} & \textbf{13.71} & \textbf{33.21} & \textbf{100.54}
      & \textbf{90\,965} & \textbf{26\,182} & \textbf{15\,511} & \textbf{7\,130} & \textbf{35\,531} & \textbf{7\,811} & \textbf{3\,465} & \textbf{695} \\
    \bottomrule
  \end{tabular*}
  \paperTableNote{\(^\dagger\)Mixed precision; all other rows use FP64.}
\end{table*}

\subsection{Power-Flow System Implementation}
\label{sec:method-system}

Our power-flow system integrates the solver into the NR pipeline and runs the other per-iteration NR computations on the GPU, such as Jacobian computation, residual computation, and voltage update.
Running these operations on the CPU would add CPU--GPU data transfers in every iteration.
For the convergence check, the system thus transfers only the per-scenario infinity norm of the residual to the host, keeping voltages and intermediate results in GPU memory across iterations.

\subsubsection{Jacobian Computation}
\label{sec:method-jacobian}
The computed complex power in \eqnref{eq:complex-power} decomposes into terms \(s_{ij}=V_i\overline{Y_{ij}V_j}\), one per nonzero \(Y_{ij}\): \(S_i^{\mathrm{calc}}=\sum_{j:Y_{ij}\neq 0}s_{ij}\).
Thus, for \(i\neq j\), a single \(Y_{ij}\) and the voltages of buses \(i\) and \(j\) suffice for up to four off-diagonal Jacobian entries,
the derivatives of \(P_i^{\mathrm{calc}}\) and \(Q_i^{\mathrm{calc}}\) with respect to \(\theta_j\) and \(v_j\).
A diagonal entry, in contrast, sums contributions from all \(s_{ij}\) of bus \(i\).

We adopt the edge-centric method (Section~\ref{sec:motivation}; \figref{fig:nr-pipeline-progression}(c),(d)).
Each thread computes \(s_{ij}\) once, derives the off-diagonal entries and diagonal contributions of that edge, and writes them to the Jacobian positions given by an index mapping.
This method requires atomic operations for diagonal entries, but it balances work across threads.

\subsubsection{Mixed Precision}
\label{sec:method-mixed-precision}
GPUs provide higher compute throughput in FP32 than in FP64~\cite{nvidia2020ga102,nvidia_h100_specs}, and FP32 values take half the storage of FP64 values, reducing memory traffic.
Because Jacobian computation and sparse linear solve are the main bottlenecks of an NR iteration, we run these operations in FP32.
Residual computation and voltage update, in contrast, run in FP64 to preserve convergence accuracy.
Because the residual is computed from large power values, its FP32 rounding error can exceed the convergence tolerance \(\tau\).

This precision assignment is grounded in inexact Newton theory~\cite{dembo1982inexact,kelley2022mixedprecision}.
With the scenario index \(b\) omitted, NR solves the linear system \(J^{(k)}\Delta x^{(k)}=-r^{(k)}\) at every iteration, but this system need not be solved exactly.
Under suitable local convergence conditions, inexact Newton theory ensures that the iteration converges if the relative residual of the FP32 correction, evaluated in FP64, satisfies
\[
\eta^{(k)} =
\frac{\|r_{64}^{(k)}+J_{64}^{(k)}\Delta x_{32}^{(k)}\|_\infty}
{\|r_{64}^{(k)}\|_\infty}
\leq \bar{\eta}<1.
\]
Here, the subscripts 64 and 32 denote the arithmetic precision, and \(\Delta x_{32}^{(k)}\) is the correction computed with an FP32 Jacobian and an FP32 linear solve.
It held at every NR update checked on the eight networks; details are given in Section~\ref{sec:results-mixed-precision}.

\section{Experimental Results}
\label{sec:results}

\subsection{Experimental Setup}
\label{sec:results-setup}

We evaluate the eight public networks in \tabref{tab:test-systems}.
Each scenario scales every bus load by an independent factor drawn uniformly within \(\pm5\%\).
Experiments run on a GeForce RTX 3090 (24 GB) with an AMD Ryzen 5 5600 and CUDA 13.2, and some also on an A100.

Among the implementations in \tabref{tab:related-work-comparison}, the power-flow baselines are MATPOWER 8.1~\cite{zimmerman2011matpower}, pandapower 3.2.1~\cite{thurner2018pandapower}, and LightSim2Grid 1.3.0~\cite{donnot2020lightsim2grid} on the CPU and the two GPU implementations with public code, ExaPF 0.13.0~\cite{exapf_batch_docs} and GPU-Sim2Grid 0.1.0~\cite{donnot2026gpusim2grid}, all in FP64.
Besides these baselines, we measure our power-flow system with cuDSS in place of our solver to isolate the effect of the solver.
Tables and figures label this variant Ours (cuDSS) and label our solver and power-flow system Ours.
Every implementation uses the same inputs, initial voltages, and convergence criterion of Section~\ref{subsec:newton-formulation}, with at most 30 NR updates.

We compare our solver with cuDSS 0.8.0, STRUMPACK 7.2.0, SuperLU\_DIST 9.2.1, GLU 3.0, and two recent solvers with public code, Caracal built on PaStiX 6.4.0 and Trojan Horse built on PanguLU 5.0.0.
On power-flow Jacobians, we compare it with cuDSS, STRUMPACK, GLU, and Caracal, and on general sparse matrices with all six.
Our solver and cuDSS use static pivoting;
our solver replaces pivots of magnitude at most \(10^{-8}\) with signed values of magnitude \(10^{-8}\).

Unless otherwise stated, we report the median of ten runs and the geometric mean across networks.
Runs are timed after warm-up to exclude JIT compilation and CUDA context creation.

\subsection{End-to-End Power-Flow Performance}
\label{sec:results-system}

\subsubsection{Single-Scenario Latency}
\tabref{tab:end-to-end} compares the host wall-time latency at \(B=1\) from the point the network input is prepared until the result is returned.
This latency includes initialization, host--GPU data transfers, and all NR iterations.
Initialization covers memory allocation, generation of the Jacobian sparsity pattern and index mapping, and analysis of the linear system.

GPU implementations need additional initialization beyond that of CPU implementations, and at \(B=1\), this cost is hard to amortize.
Indeed, GPU-Sim2Grid and ExaPF were slower than the CPU-based LightSim2Grid on all eight networks.
With mixed precision, our system achieved the lowest latency on every network
and was \(1.66\times\), \(9.94\times\), and \(8.54\times\) faster than LightSim2Grid, ExaPF, and GPU-Sim2Grid, respectively.
At the same mixed precision, our system was \(3.90\times\) faster than Ours (cuDSS), because our solver both reduces the analysis cost and accelerates the NR iterations.
ExaPF and GPU-Sim2Grid also use cuDSS, yet Ours (cuDSS) was \(2.55\times\) and \(2.19\times\) faster, respectively.
Even in FP64, Ours (cuDSS) remained \(2.48\times\) and \(2.13\times\) faster, so this gap does not come from precision.
Against ExaPF, the gap lies mainly in the NR iterations, which were \(2.36\times\) faster.
Against GPU-Sim2Grid, the NR iterations differed by only \(1.12\times\), so most of the gap comes from initialization and host--GPU data transfers.

\subsubsection{Batched Throughput}
Unlike single-scenario latency, batched throughput measures how fast an implementation processes many scenarios
that share the grid topology.
Throughput is computed as \(B/t_{\mathrm{NR}}\), where \(t_{\mathrm{NR}}\) is the host wall time of the NR iterations excluding initialization.
For GPU implementations, we doubled \(B\) from 1 to 32\,768 or until the GPU ran out of memory, and took the highest throughput as the peak.
Implementations that use cuDSS can combine the \(B\) systems into one block-diagonal matrix (block-diagonal execution) or solve them independently after one shared analysis (uniform-batch execution).
We ran both and report the higher peak in \tabref{tab:end-to-end}.
CPU implementations used all six physical cores up to \(B=1024\): LightSim2Grid ran its batch interface with six threads, and MATPOWER and pandapower used six processes.

In \tabref{tab:end-to-end}, our system achieved the highest peak NR throughput on every network in both mixed precision and FP64.
Compared with LightSim2Grid, the fastest CPU implementation, it achieved \(28.05\times\) the peak NR throughput with mixed precision and \(9.92\times\) in FP64.
Among GPU implementations, our system with mixed precision achieved \(26.96\times\) and \(7.71\times\) the peak NR throughput of ExaPF and GPU-Sim2Grid, respectively, and \(9.54\times\) and \(2.73\times\) in FP64.

This advantage comes mainly from our solver.
Replacing only the linear solver, cuDSS, with our solver increased the peak NR throughput by \(6.51\times\) on the RTX 3090 with mixed precision.
In contrast, between GPU-Sim2Grid and Ours (cuDSS), the rest of the NR pipeline made little difference.
With cuDSS in FP64 as the linear solver of both, Ours (cuDSS) reached only \(1.04\times\) the peak NR throughput of GPU-Sim2Grid.
The advantage of our system is not limited to consumer GPUs such as the RTX 3090.
On the A100, our system with mixed precision achieved \(22.01\times\), \(7.21\times\), and \(6.62\times\) the peak NR throughput of ExaPF, GPU-Sim2Grid, and Ours (cuDSS), respectively.

\subsubsection{Convergence, Accuracy, and Mixed Precision}
\label{sec:results-mixed-precision}
This section examines the accuracy of our system and the effect of mixed precision.
To check numerical stability, we widened the bus-load scaling factor from \(\pm5\%\) to \(\pm25\%\) in steps of 5\%.
In \tabref{tab:convergence-accuracy}, our system with mixed precision converged in every scenario at all five ranges.
With the entire NR pipeline in FP32, in contrast, no run at \(B=256\) converged within 30 NR updates.
As Section~\ref{sec:method-mixed-precision} explains, NR converges locally when the residual is computed in FP64 and the relative residual \(\eta^{(k)}\) of the FP32 correction stays below a bound smaller than 1.
Over all scenarios and NR updates at \(B=256\), \(\eta_{\max}\) in \tabref{tab:convergence-accuracy} stayed at most \(6.46\times10^{-3}\), satisfying this condition.
The mixed-precision solutions therefore closely matched those of MATPOWER FP64, with maximum absolute errors of \({2.13\times10^{-8}}\) p.u. in voltage magnitude and \(1.10\times10^{-6}\) degrees in phase angle, both at \(\pm25\%\).

\begin{table}[t]
  \centering
  \caption{Convergence, voltage accuracy, and speed of our system with mixed precision by load range}
  \label{tab:convergence-accuracy}
  \paperTableStyle
  \begin{tabular*}{\columnwidth}{@{\extracolsep{\fill}}ccccccc@{}}
    \toprule
    & \multicolumn{3}{c}{\(B=1\)--\(1024\)} & \multicolumn{3}{c}{\(B=256\)} \\
    \cmidrule(lr){2-4}\cmidrule(l){5-7}
    & & \multicolumn{2}{c}{Max. voltage error} & \multicolumn{2}{c}{Mixed / FP64} & \\
    \cmidrule(lr){3-4}\cmidrule(lr){5-6}
    Load & Converged & Magnitude & Angle & NR time & NR & \\
    range & (\%) & (p.u.) & (degree) & (ms) & updates & \(\eta_{\max}\) \\
    \midrule
    \(\pm5\%\) & 100.0 & \(5.41\times10^{-10}\) & \(1.76\times10^{-7}\) & 26.7 / 76.4 & 4.8 / 4.5 & \(6.24\times10^{-3}\) \\
    \(\pm10\%\) & 100.0 & \(6.39\times10^{-10}\) & \(1.62\times10^{-7}\) & 28.3 / 79.1 & 5.1 / 4.6 & \(5.03\times10^{-3}\) \\
    \(\pm15\%\) & 100.0 & \(7.23\times10^{-10}\) & \(1.26\times10^{-7}\) & 28.3 / 79.1 & 5.1 / 4.6 & \(5.23\times10^{-3}\) \\
    \(\pm20\%\) & 100.0 & \(1.09\times10^{-9}\) & \(1.90\times10^{-7}\) & 28.3 / 79.1 & 5.1 / 4.6 & \(6.11\times10^{-3}\) \\
    \(\pm25\%\) & 100.0 & \(2.13\times10^{-8}\) & \(1.10\times10^{-6}\) & 28.3 / 88.0 & 5.2 / 5.1 & \(6.46\times10^{-3}\) \\
    \bottomrule
  \end{tabular*}
  \paperTableNote{Voltage error: absolute difference from the MATPOWER solution of the same input. \(\eta_{\max}\): largest \(\eta_b^{(k)}\) of Section~\ref{sec:method-mixed-precision} over all scenarios and NR updates.}
\end{table}

Mixed precision shortened the NR time by lowering the cost of each NR update without adding many updates.
As shown in \tabref{tab:convergence-accuracy}, at \(B=256\) it averaged 4.8--5.2 NR updates, similar to the 4.5--5.1 of FP64, while its per-update host wall time was \(1.14\times\) that of FP32, against \(3.54\times\) for FP64.
As a result, mixed precision shortened the total NR time over FP64 by \(2.87\times\) in geometric mean, and by \(3.11\times\) at \(\pm25\%\), where the two update counts were nearly equal.
This gain, however, shrinks as GPU FP64 throughput rises.
The \(2.87\times\) was measured on the RTX 3090, whose FP64 throughput is \(1/64\) of FP32.
On the A100, where the ratio is \(1/2\), mixed precision achieved only \(1.33\times\) the NR throughput of FP64 at \(B=256\).

\subsection{Sparse Linear Solver Analysis}
\label{sec:results-linear}

\begin{figure}[t]
  \centering
  \includegraphics[width=1.0\columnwidth]{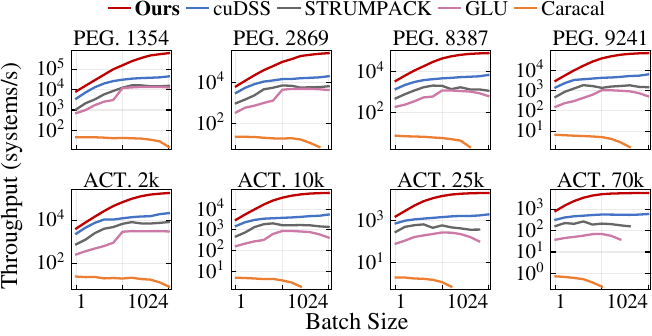}
  \caption{Batched FP32 factorization--solve throughput with host synchronization on the eight networks.}
  \label{fig:linear-throughput}
\end{figure}

\figref{fig:linear-throughput} compares the batched factorization--solve throughput of our solver
with that of cuDSS, STRUMPACK, GLU, and Caracal on the eight power-flow Jacobians, all in FP32.
STRUMPACK, GLU, and Caracal solve the \(B\) systems as one block-diagonal matrix.
For cuDSS, we measured both block-diagonal and uniform-batch execution and plot the faster one at each batch size.
Our solver processes the \(B\) systems directly as a batch.
Every solver performs reordering and symbolic analysis once.
Throughput is measured over repeated factorization--solve runs in which only the Jacobian values change.

Our solver had the highest throughput on every network at every batch size.
On the eight networks, its speedup over cuDSS rose from \(6.13\times\) at \(B=16\) to \(11.98\times\) at \(B=256\) and was still \(11.14\times\) at \(B=1024\).
At \(B=256\), the speedup was \(13.38\times\) for factorization and \(9.13\times\) for triangular solve.
Across the tested batch sizes, the peak throughput of our solver was \(31.44\times\) that of STRUMPACK, \(64.51\times\) that of GLU, and \(10\,536\times\) that of Caracal.

\subsubsection{Comparison with cuDSS}
\label{sec:results-execution}

At large batch sizes, the advantage of our solver comes from better latency hiding and fewer instructions.
For PEGASE 9241 at \(B=1024\) in \tabref{tab:ncu-batch}, the factorization kernels of our solver ran \(15.0\times\) faster than those of cuDSS.
First, both solvers use nearly all SMs, but our solver keeps more resident warps per SM, so other warps can issue instructions while some wait for memory.
The \textit{SM utilization} of the two solvers was similar at 98--99\%, but the \textit{achieved occupancy} of our solver was 52\%, twice that of cuDSS.
Our solver had 1.1 \textit{eligible warps} per scheduler versus 0.2 for cuDSS.
Its \textit{issue active} was 52\% versus 19\% for cuDSS, and its \textit{DRAM throughput} reached 54\% of peak versus 5\%.
Second, our solver executed 2.6M \textit{warp instructions} per linear system, \(5.6\times\) fewer than the 14.9M of cuDSS.

At small batch sizes, in contrast, the advantage of our solver shrinks because of insufficient task parallelism.
At \(B=1\), the \textit{SM utilization} of our solver was 23\%, lower not only than its 98\% at \(B=1024\) but also than the 51\% of cuDSS.
As explained in Section~\ref{sec:limited-parallelism}, at small batch sizes, too few independent fronts near the assembly-tree root limit task parallelism.
Even so, our solver executed 8.6M instructions per system at \(B=1\), \(4.1\times\) fewer than cuDSS's 35.2M, so its factorization kernels remained \(2.15\times\) faster, down from \(15.0\times\) at \(B=1024\).

\subsubsection{Analysis Phase}
\label{sec:results-reordering}

\begin{table}[t]
  \centering
  \caption{Reordering graph: changing the Jacobian graph to the power-grid graph at \(B=256\), both with tallest-child merging}
  \label{tab:reordering-graph}
  \paperTableStyle
  \newlength{\rgVert}\settowidth{\rgVert}{134\,104}%
  \newlength{\rgAna}\settowidth{\rgAna}{37.4}%
  \newlength{\rgSol}\settowidth{\rgSol}{0.546}%
  \newcommand{\rgPair}[3]{\makebox[#1][r]{#2}\,$\rightarrow$\,\makebox[#1][l]{#3}}%
  \begin{tabular*}{\columnwidth}{@{}l@{\extracolsep{\fill}}ccc@{}}
    \toprule
    Network & Graph vertices & Analysis (ms) & Sparse linear solve (ms) \\
    \midrule
    PEG. 1354 & \rgPair{\rgVert}{2\,447}{1\,353} & \rgPair{\rgAna}{4.05}{1.80} & \rgPair{\rgSol}{0.546}{0.581} \\
    PEG. 2869 & \rgPair{\rgVert}{5\,227}{2\,868} & \rgPair{\rgAna}{9.09}{3.56} & \rgPair{\rgSol}{1.26}{1.25} \\
    PEG. 8387 & \rgPair{\rgVert}{14\,908}{8\,386} & \rgPair{\rgAna}{33.5}{10.8} & \rgPair{\rgSol}{3.47}{3.45} \\
    PEG. 9241 & \rgPair{\rgVert}{17\,036}{9\,240} & \rgPair{\rgAna}{37.4}{12.2} & \rgPair{\rgSol}{4.10}{4.17} \\
    ACT. 2000 & \rgPair{\rgVert}{3\,607}{1\,999} & \rgPair{\rgAna}{7.22}{3.51} & \rgPair{\rgSol}{1.84}{1.76} \\
    ACT. 10k & \rgPair{\rgVert}{18\,544}{9\,999} & \rgPair{\rgAna}{41.1}{12.2} & \rgPair{\rgSol}{5.02}{4.82} \\
    ACT. 25k & \rgPair{\rgVert}{47\,246}{24\,999} & \rgPair{\rgAna}{122}{30.7} & \rgPair{\rgSol}{13.9}{13.7} \\
    ACT. 70k & \rgPair{\rgVert}{134\,104}{69\,999} & \rgPair{\rgAna}{398}{92.2} & \rgPair{\rgSol}{48.1}{44.7} \\
    \midrule
    Geomean & \(-45.6\%\) & \(3.00\times\) & \(1.01\times\) \\
    \bottomrule
  \end{tabular*}
\end{table}

\tabref{tab:reordering-graph} compares the two reordering graphs.
Using the power-grid graph instead of the Jacobian graph reduced the vertex count
by 45.6\% and made the analysis \(3.00\times\) faster.
The sparse linear solve time at \(B=256\), in contrast, decreased by 1.4\%;
performance was thus maintained despite the changed ordering.

To find the source of the shorter analysis time,
we timed reordering separately.
Reordering, including graph construction, became \(5.09\times\) faster,
and its analysis-time share fell from 74.7\% to 44.0\%.

\tabref{tab:panel-merging} compares panel merging methods
with power-grid-based reordering fixed.
Compared with relaxed merging, tallest-child merging
reduced the number of assembly-tree levels by 39--55\%
and increased the average number of fronts per level by \(1.82\times\).
The resulting changes in front sizes increased the factorization FLOPs,
estimated as \(\frac{2}{3}\sum_p(f_p^3-u_p^3)\), by only 1.6\%.
On ACTIVSg 25k and 70k, however, the FLOPs decreased by 7.5\% and 14.1\%, respectively,
because fronts of size 65 or larger required fewer operations.
Despite this overall increase in FLOPs, the sparse linear solve at \(B=1\) became \(1.65\times\) faster.
The gain from the reduced assembly-tree height and higher task parallelism thus outweighed the added operations.
At \(B=256\), the speedup fell to \(1.19\times\).
At larger batch sizes, batch parallelism already offsets the limited task parallelism, so additional fronts per level yield a smaller gain.

Tallest-child merging increased the analysis time by 1.9\%,
but at \(B=256\), a single factorization--solve offset it on every network.
Since the number of NR updates averages 4.9 (3--7),
the gain over repeated sparse linear solves
exceeds the extra analysis cost.

\begin{table}[t]
  \centering
  \caption{Panel merging: changing relaxed merging to tallest-child merging, both with power-grid-based reordering}
  \label{tab:panel-merging}
  \paperTableStyle
  \begin{tabular*}{\columnwidth}{@{}l@{\extracolsep{\fill}}cccr@{\extracolsep{0pt}\,$\rightarrow$\,}l@{\extracolsep{\fill}\hspace{2\tabcolsep}}r@{\extracolsep{0pt}\,$\rightarrow$\,}l@{}}
    \toprule
    & & & Factor. & \multicolumn{4}{c}{Sparse linear solve (ms)} \\
    \cmidrule(l){5-8}
    Network & Levels & Fronts/level & flops & \multicolumn{2}{c}{\(B=1\)} & \multicolumn{2}{c}{\(B=256\)} \\
    \midrule
    PEG. 1354 & 12 $\rightarrow$ 7 & 78 $\rightarrow$ 138 & \(+6.7\%\) & 0.198 & 0.127 & 0.719 & 0.581 \\
    PEG. 2869 & 15 $\rightarrow$ 7 & 135 $\rightarrow$ 270 & \(+11.0\%\) & 0.308 & 0.164 & 1.60 & 1.25 \\
    PEG. 8387 & 18 $\rightarrow$ 9 & 311 $\rightarrow$ 580 & \(+2.8\%\) & 0.446 & 0.269 & 3.97 & 3.45 \\
    PEG. 9241 & 18 $\rightarrow$ 9 & 343 $\rightarrow$ 634 & \(+1.8\%\) & 0.496 & 0.308 & 5.01 & 4.17 \\
    ACT. 2000 & 17 $\rightarrow$ 8 & 91 $\rightarrow$ 155 & \(+8.7\%\) & 0.376 & 0.220 & 2.26 & 1.76 \\
    ACT. 10k & 22 $\rightarrow$ 10 & 311 $\rightarrow$ 658 & \(+6.3\%\) & 0.594 & 0.315 & 5.47 & 4.82 \\
    ACT. 25k & 24 $\rightarrow$ 14 & 694 $\rightarrow$ 1\,182 & \(-7.5\%\) & 0.879 & 0.596 & 15.3 & 13.7 \\
    ACT. 70k & 33 $\rightarrow$ 20 & 1\,433 $\rightarrow$ 2\,331 & \(-14.1\%\) & 1.60 & 1.07 & 49.7 & 44.7 \\
    \midrule
    Geomean & \(-48.2\%\) & \(+82.3\%\) & \(+1.6\%\) & \multicolumn{2}{c}{\(1.65\times\)} & \multicolumn{2}{c}{\(1.19\times\)} \\
    \bottomrule
  \end{tabular*}
\end{table}

\subsubsection{Warp-Packing}
\label{sec:results-warp-packing}

In \tabref{tab:kernel-design}, we apply optimizations one at a time to the factorization kernel on PEGASE 9241 at \(B=256\).
First, keeping small fronts in shared memory cut DRAM traffic from 6.4~MB to 4.2~MB and kernel time from 99.2 to 60.5~\(\mu\mathrm{s}\).
However, CTA-per-front execution gives small fronts excess threads, so \textit{Barrier} stalls reached 35.8\% and lane utilization was 52.3\%.

An intermediate step that assigns one warp to each small front (\(w=32\)) separates the two effects of warp-packing.
Replacing CTA synchronization with warp synchronization reduced \textit{Barrier} stalls to 4.0\% and shortened the kernel time by \(1.87\times\) to 32.4~\(\mu\mathrm{s}\).
However, each front still occupied 32 lanes and a 32-wide shared-memory tile, so small fronts left lanes idle.
To use these lanes, warp-packing places several fronts in one warp, each in a subwarp whose width matches the front size.
As a result, lane utilization rose from 57.6\% to 63.5\%.
Because one warp instruction now processes several fronts, warp instructions decreased from 9.8M to 4.3M.
With less shared memory per front, more fronts ran concurrently, and the kernel time fell by a further \(2.34\times\) to 13.9~\(\mu\mathrm{s}\).

Finally, the small kernel keeps reused values in registers to reduce the shared-memory accesses made at each pivot.
This reduced shared-memory accesses from 497k to 208k and shortened the kernel time by a further \(1.45\times\) to 9.52~\(\mu\mathrm{s}\).

\begin{table}[t]
  \centering
  \caption{Nsight Compute metrics per linear system as factorization optimizations are added, on PEGASE 9241 at \(B=256\)}
  \label{tab:kernel-design}
  \paperTableStyle
  \begin{tabular*}{\columnwidth}{@{\extracolsep{\fill}}lccccc@{}}
    \toprule
    & Global & + On-chip & + Warp & + Warp & + Register \\
    \multicolumn{1}{c}{Metric} & memory & fronts & per front & packing & reuse \\
    \midrule
    Kernel time ($\mu$s) & 99.2 & 60.5 & 32.4 & 13.9 & 9.52 \\
    Instructions (M) & 23.5 & 20.9 & 9.8 & 4.3 & 2.6 \\
    DRAM traffic (MB) & 6.4 & 4.2 & 4.1 & 4.5 & 4.5 \\
    Shared accesses (k) & 771 & 1\,837 & 648 & 497 & 208 \\
    \textit{Barrier} (\%) & 36.1 & 35.8 & 4.0 & 6.8 & 9.7 \\
    Lane utilization (\%) & 50.1 & 52.3 & 57.6 & 63.5 & 76.4 \\
    \bottomrule
  \end{tabular*}
  \paperTableNote{The first two columns use one 256-thread CTA per front.}
\end{table}

\subsubsection{Gather-Based Extend-Add}
\label{sec:results-extend-add}

\begin{figure}[t]
  \centering
  \includegraphics[width=0.8\columnwidth]{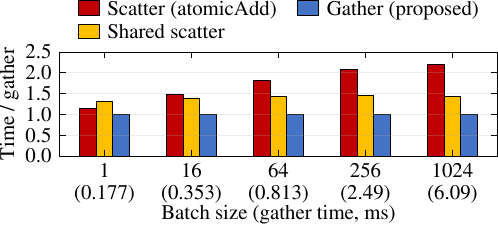}
  \caption{Factorization time relative to gather, geometric mean over eight networks, or seven at \(B=1024\).}
  \label{fig:extend-add-ablation}
\end{figure}

\figref{fig:extend-add-ablation} compares the factorization time of the three extend-add schemes in \algorithmref{alg:extend-add}: scatter, shared scatter, and gather.
The speedup of gather over scatter grew with batch size, from $1.15\times$ at $B=1$
to $2.20\times$ at $B=1024$.
Shared scatter was also $1.43\times$ faster than scatter at $B=256$,
but gather was a further $1.46\times$ faster.
On PEGASE 9241 at \(B=256\), gather needed 532 MB, close to the 530 MB of scatter, and storage reuse cut it to 403 MB, as computed from the storage layout built during analysis.

The speedup of gather comes from removing the global-memory updates to the parent front.
On PEGASE 9241 at \(B=256\), shared scatter issued 92.4\% fewer global atomic adds than scatter, reducing the DRAM traffic of the whole batch from 2\,151 MB to 1\,528 MB.
Gather, which issues no global atomic adds, reduced it further to 1\,197 MB.
To check whether atomicity itself is costly, we ran a control variant that replaces the global atomic adds of scatter with plain additions.
This variant gives wrong results but performs the same additions non-atomically. Its execution time differed from that of scatter by only about 3\%.
With the DRAM traffic reduction above, this suggests that the memory traffic of the updates, rather than atomicity itself, accounts for most of the cost of scatter.

\subsubsection{Kernel Selection}
\label{sec:results-selection}

To analyze the effect of kernel selection, \tabref{tab:selection-ablation} compares four selection policies with Oracle.
Fixed mapping runs every front with the large kernel and a fixed number of threads.
DP-only considers only front size: it runs fronts with \(f_p\le32\) with the small kernel at the narrowest subwarp width that holds the front, and the other fronts with the large kernel.
TP-only runs every front with the large kernel and sets the threads per front by the number of tasks at the level.
The proposed selector considers both, following \algorithmref{alg:kernel-selection}.
For each network and batch size, Oracle runs every candidate configuration of each level 20 times and keeps the fastest.
The candidates cover the entire selection space of \algorithmref{alg:kernel-selection}.

\begin{table}[t]
  \centering
  \caption{Kernel selection policies: factorization--solve time ratios relative to Oracle, geometric mean over eight networks}
  \label{tab:selection-ablation}
  \paperTableStyle
  \begin{tabular*}{\columnwidth}{@{\extracolsep{\fill}}lcccc@{}}
    \toprule
    \multicolumn{1}{c}{Policy} & \(B=1\) & \(B=16\) & \(B=64\) & \(B=256\) \\
    \midrule
    Fixed mapping & 2.38 & 2.45 & 2.93 & 3.52 \\
    DP-only & 2.33 & 1.57 & 1.23 & 1.09 \\
    TP-only & 1.12 & 1.97 & 2.83 & 3.52 \\
    Selector (ours) & 1.07 & 1.11 & 1.09 & 1.05 \\
    \midrule
    Oracle & 1.00 (0.304 ms) & 1.00 (0.599 ms) & 1.00 (1.32 ms) & 1.00 (3.82 ms) \\
    \bottomrule
  \end{tabular*}
\end{table}

In \tabref{tab:selection-ablation}, the selector took \(1.05\)--\(1.11\times\) as long as Oracle at every batch size, whereas Fixed mapping took \(2.38\)--\(3.52\times\).
TP-only approached Oracle at small batch sizes and DP-only at large ones, but at the other end they took up to \(3.52\times\) and \(2.33\times\) as long as Oracle, respectively.
At the intermediate batch sizes, \(B=16\) and \(B=64\), even the faster of the two took \(1.57\times\) and \(1.23\times\) as long as Oracle, compared with \(1.11\times\) and \(1.09\times\) for the selector.

DP-only reduces the threads per front by front size even at levels with few tasks, leaving the GPU with too few warps at small batch sizes.
In NCU measurements of the factorization of PEGASE 9241 at \(B=1\), the \textit{achieved occupancy} was 8.7\% for DP-only and 40.0\% for the selector.
TP-only, in contrast, runs even small fronts as separate CTAs that each hold a whole front in shared memory, which at large batch sizes limits the CTAs resident per SM despite ample tasks.
At \(B=256\), the \textit{achieved occupancy} was 9.5\% for TP-only and 43.9\% for the selector.
Because the selector weighs both conditions at each level, it stayed close to Oracle at every batch size.

\subsubsection{Performance and Accuracy on General Sparse Matrices}
\label{sec:results-generality}

\begin{figure}[t]
  \centering
  \includegraphics[width=\columnwidth]{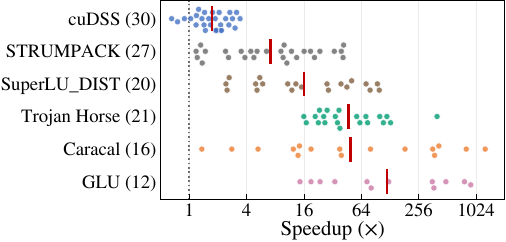}
  \caption{FP64 factorization--solve speedup of our solver over each solver at \(B=1\) on an A100. Each dot is a SuiteSparse matrix the solver solved within three minutes with a normwise backward error of at most \(10^{-8}\); bars: geometric means.}
  \label{fig:suitesparse}
\end{figure}

To test whether our solver retains its advantage on sparse matrices other than power-flow Jacobians, we solved 30 matrices from the SuiteSparse Matrix Collection~\cite{davis2011collection} in FP64 at \(B=1\) on an A100.
These matrices lack the power-grid graph used in Section~\ref{sec:method-reordering}, so our solver applies METIS to the graph of each matrix as general-purpose solvers do; the rest of the solver is unchanged.
We report the median of three factorization--solve runs, excluding analysis.
Our solver took 0.97--3\,131 ms per matrix, 43.4 ms in geometric mean.
As \figref{fig:suitesparse} shows, our solver was faster than cuDSS on 27 of the 30 matrices, by \(1.72\times\) in geometric mean.
It was also faster than STRUMPACK, SuperLU\_DIST, Caracal, Trojan Horse, and GLU on every matrix that each of them solved, with geometric-mean speedups of \(7.12\times\), \(16.03\times\), \(49.18\times\), \(46.86\times\), and \(117.94\times\), respectively.

The advantage of our solver was largest on matrices dominated by small fronts.
On the 13 matrices in which at least 90\% of fronts had \(f_p\le32\), our solver was faster than cuDSS on every matrix, by \(2.19\times\) in geometric mean.
The speedup fell to \(1.48\times\) on the seven matrices with 50--90\% small fronts and to \(1.41\times\) on the ten in which large fronts were the majority.
Because our solver is optimized for small fronts, its advantage is smaller on matrices with many large fronts.
Our solver was slower than cuDSS on nd24k, audikw\_1, and cage12, with speedups of \(0.65\)--\(0.89\times\).
This is likely because the panel-width limit \(N_{\max}=32\) in Section~\ref{sec:method-panel-merging} splits each front with \(n_p>32\) into fronts of at most 32 pivots, which have lower arithmetic intensity (Section~\ref{sec:memory-bound}) and run in sequence on the large kernel.

Our solver kept accuracy comparable to that of cuDSS without exchanging rows.
Our solver, cuDSS, and STRUMPACK used matching and scaling, and only STRUMPACK used dynamic pivoting.
We measured the normwise backward error of the solution \(x\):
\begin{equation}
e_{\mathrm{bwd}}
=
\frac{\|b-Ax\|_\infty}{\|A\|_\infty\|x\|_\infty+\|b\|_\infty}.
\label{eq:backward-error}
\end{equation}
The backward error of our solver was at most \(10^{-12}\) on 27 of the 30 matrices.
On the other three, onetone1, onetone2, and twotone, it was \(0.38\)--\(1.58\times\) that of cuDSS and smaller than that of STRUMPACK.

\section{Conclusion}
\label{sec:conclusion}

This paper traced the sparse-linear-solve bottleneck of GPU AC power flow to two structural properties of power-flow Jacobians: most fronts are small, and the number of independent fronts varies across assembly-tree levels.
We proposed a GPU sparse LU solver tailored to these properties and an AC power-flow system that runs the entire NR pipeline on the GPU with this solver.

At \(B=256\) in FP32, our solver delivered \(11.98\times\) the factorization--solve throughput of cuDSS in geometric mean.
With mixed precision, our power-flow system achieved \(26.96\times\) and \(7.71\times\) the peak NR throughput of ExaPF and GPU-Sim2Grid, respectively.
The advantage of our solver extended beyond power-flow Jacobians to other sparse matrices with many small fronts.
In FP64 on an A100, our solver was faster than cuDSS on 27 of 30 SuiteSparse matrices, including all 13 in which at least 90\% of fronts were small.

Because our solver is designed to solve many scenarios as a batch on matrices with many small fronts, its advantage shrank as the share of large fronts increased, and it was slower than cuDSS on three SuiteSparse matrices.
At small batch sizes such as \(B=1\), it underuses the GPU because few independent fronts lie near the assembly-tree root.
Finally, scenarios in one batch must share a sparsity pattern.
Our power-flow system therefore assumes a common grid topology and bus types and cannot batch scenarios that violate it.

\begin{acks}
Claude (Anthropic) was used to prepare all figures, ChatGPT (OpenAI) and Claude to translate and revise the text, and Codex (OpenAI) and Claude Code to write and refactor the code. The authors reviewed and verified all tool-generated content and take full responsibility for this article.
\end{acks}

\bibliographystyle{ACM-Reference-Format}
\bibliography{reference}

\end{document}